\documentclass{article}
\usepackage{graphicx} 
\usepackage{amsmath}
\usepackage{amssymb}
\usepackage{amsthm,color,bm}
\usepackage[normalem]{ulem}

\newtheorem{thm}{Theorem}[section]
\newtheorem{prop}[thm]{Proposition}
\newtheorem{lemma}[thm]{Lemma}
\newtheorem{coro}[thm]{Corollary}
\newtheorem{defi}[thm]{Definition}
\newtheorem{rmk}[thm]{Remark}

\newcommand{\bea}{\begin{eqnarray}}
\newcommand{\eea}{\end{eqnarray}}
\newcommand{\beano}{\begin{eqnarray*}}
\newcommand{\eeano}{\end{eqnarray*}}
\newcommand{\beq}{\begin{equation}}
\newcommand{\eeq}{\end{equation}}

\numberwithin{equation}{section}

     \def\fF{{\mathfrak F}}

\def\fa{{\mathfrak a}}     \def\fb{{\mathfrak b}}     
\def\fg{{\mathfrak g}}              \def\fl{{\mathfrak l}}
\def\fm{{\mathfrak m}}          \def\fo{{\mathfrak o}}   
          \def\fs{{\mathfrak s}}

        \def\cR{{\cal R}}
\def\cS{{\cal S}}

\newcommand{\CC}{{\mathbb C}}

    \def\sT{\mathsf{T}}

\def\eE{\mathrm{E}}
\def\fF{\mathrm{F}}
\def\teE{\tilde{\mathrm{E}}}
\def\tfF{\tilde{\mathrm{F}}}
\def\nusp{\varrho}

\def\bP{\bm{P}}
\def\bQ{\bm{Q}}
\def\bF{\bm{F}}
\def\bT{\bm{T}}

\def\bI{\mathbf{I}}
\def\ta{t}
\def\bta{\bm{t}}
\def\ee{\mathsf{e}}
\def\is{\imath}

\def\dem{\mathrm{d}}
\def\dep{\bar{\mathrm{d}}}
\def\YR{Y}
\def\YD{Y^D}
\def\rt{\mathsf{r}}
\def\hD{\varkappa}
\def\xiD{\xi}

\def\Rel#1{\mathcal{R}^{#1}}
\def\fzz{W}
\def\fzc{\mathsf{w}}
\def\wzz{\mathcal{W}}

\def\gr{\mathrm{gr}}

\begin{document}

\vspace{12pt}

\begin{center}
\begin{LARGE}
{\bf Center and Gauss decomposition\\[1ex] of the Yangian $\YR(\fg_2)$}
\end{LARGE}

\vspace{10mm}

\begin{large}
A.~Liashyk${}^{a}$, S.~Pakuliak${}^{b}$ and E.~Ragoucy${}^{b}$
\end{large}

\vspace{10mm}

${}^a$ {\it Beijing Institute of Mathematical Sciences and Applications (BIMSA),\\
No. 544, Hefangkou Village Huaibei Town, Huairou District Beijing 101408, China}

\vspace{2mm}

${}^b$ {\it Laboratoire d'Annecy de Physique Théorique (LAPTh)\\ 
CNRS $\&$ Universit\'e Savoie Mont Blanc\\
Chemin de Bellevue, BP 110, F-74941, Annecy-le-Vieux cedex, France}
\vspace{2mm}

E-mails: liashyk@bimsa.cn, pakuliak@lapth.cnrs.fr, ragoucy@lapth.cnrs.fr


\end{center}

\begin{abstract}
\noindent 
We consider the extended Yangian $X(\fg_2)$ based on the Lie algebra $\fg_2$.
We determine its center, and show that it can be generated by any of three central elements, that we construct.
We show that these three central elements are connected one to each other. 

Then, defining the Yangian $\YR(\fg_2)$ as the quotient of $X(\fg_2)$ by its center,
we construct the Gauss decomposition of $\YR(\fg_2)$ and describe the relations in $\YR(\fg_2)$ in terms of the relations between Gauss generators.
This provides an isomorphism to the Yangian $\YD(\fg_2)$ in its Drinfeld's new realization.

\end{abstract}

\begin{center}
\end{center}

\section{Introduction}
Yangians are Hopf algebras associated with finite-dimensional simple Lie algebras, originally introduced by Drinfeld \cite{D85} as rational deformations of universal enveloping algebras of current Lie algebras. They play a central role in the theory of quantum integrable systems, where they provide the algebraic framework underlying rational solutions of the Yang–Baxter equation, quantum spin chains, and the algebraic Bethe ansatz. Two fundamental realizations of Yangians are particularly relevant: Drinfeld's presentations \cite{Dnew}, expressed in terms of generators associated with the roots of the underlying Lie algebra, and the RTT presentation \cite{FRT}, based on the matrix form of the Yang–Baxter equation.

For the classical Lie algebras, the RTT approach has been extensively developed, leading to explicit descriptions of the corresponding Yangians and their extended versions. In particular, the extended Yangians associated with orthogonal and symplectic Lie algebras provide a natural framework in which the RTT relations are imposed independently of the additional central relations defining the usual Yangians \cite{AMR06,W18}. This construction is especially convenient for studying Hopf algebra structures, Gauss decompositions, and representations \cite{AMR06, JLM17}.

The case of the exceptional Lie algebra $\mathfrak g_2$ presents additional difficulties arising from its exceptional root system and the structure of its fundamental representations. The smallest nontrivial irreducible representation of $\mathfrak g_2$ is seven-dimensional and carries an invariant symmetric bilinear form, together with an invariant alternating three-form. Consequently, the associated rational $R$-matrix involves invariant operators beyond the identity and permutation operators that appear in the simplest RTT constructions \cite{O86}. These additional structures reflect the exceptional nature of $\mathfrak g_2$ and play an essential role in the algebraic relations satisfied by the corresponding monodromy matrix.

The Yangian $Y(\mathfrak g_2)$ can be described through Drinfeld's realization, which provides a uniform definition for all simple Lie algebras. An alternative description is obtained from the rational $R$-matrix acting in the tensor product of two seven-dimensional fundamental representations. This leads naturally to an RTT algebra generated by the coefficients of a matrix-valued formal series $T(u)$, subject to the relation
\begin{equation*}
R(u-v)T_1(u)T_2(v) = T_2(v)T_1(u)R(u-v).
\end{equation*}
The algebra defined by these relations, before imposing the appropriate normalization conditions associated with the exceptional invariant tensors, is referred to as the extended Yangian $X(\mathfrak g_2)$ \cite{MRR16}.

The distinction between $X(\mathfrak g_2)$ and $Y(\mathfrak g_2)$ is important. As in the classical orthogonal and symplectic cases \cite{AMR06}, the extended RTT algebra allows additional central degrees of freedom, whereas the usual Yangian is obtained by imposing suitable relations on these central elements. The resulting construction provides a matrix realization of the Yangian and establishes a connection between the RTT formalism and Drinfeld's presentations.

The purpose of the present work is to investigate the algebraic structure of $X(\mathfrak g_2)$ and its relation to $Y(\mathfrak g_2)$, with particular emphasis on the consequences of the exceptional invariant tensors for the RTT relations. It allows us to study the Gauss decomposition  and the current realization of $Y(\mathfrak g_2)$ that we construct explicitly. Although the isomorphism between these two presentations was established in \cite{W18},
an explicit correspondence between their generators was still lacking. The present paper fills this gap.
Such an approach provides a starting point for the construction of Bethe vectors in quantum integrable models with exceptional symmetry.

The plan of the paper is as follows. In section \ref{sect:Xg2}, we introduce the extended Yangian $X(\fg_2)$ for the Lie algebra $\fg_2$ in its FRT presentation. Its $R$-matrix is introduced and we provide some of its basic properties. The center of $X(\fg_2)$ is studied in section \ref{sect:center}. We construct three different generating functions for the generators of the center. The relations between these three generating functions are also computed. 
The Yangian $Y(\fg_2)$ is the quotient of the extended Yangian $X(\fg_2)$ by its center. In section \ref{sect:gauss} we study the Gauss decomposition of the monodromy matrix, and explicitly connect the current generators in the Drinfeld new realization of $Y(\fg_2)$ to this Gauss decomposition and to the monodromie matrix entries. Appendices gather different technical proofs and properties.

\section{The extended Yangian $X(\fg_2)$ in the FRT presentation\label{sect:Xg2}}
The FRT presentation of the extended Yangian $X(\fg_2)$ relies on the introduction of an $R$-matrix and a monodromy matrix. 
We mostly follow the presentation done in \cite{MRR16}, with a noticeable change of indices, see details in appendix \ref{app:beta}.
Our choice of $\beta$ is dictated by the future use of the Bethe ansatz  to study integrable models based on the Yangian $\YR(\fg_2)$. 
The results presented in this section are not new, see e.g. \cite{O86,MRR16}.

\subsection{The $\bP,\bQ,\bF$ matrices and the vector $\beta$}
For $i\in\{-3,-2,-1,0,1,2,3\}$ let $i'=-i$.  
To define the $R$-matrix of the Yangian $Y(\fg_2)$, we introduce the following matrices, acting on the tensor product of two $\CC^7$ spaces:
\begin{equation}
\bP=\sum_{i,j=3'}^3 \ee^{i,j}\otimes \ee^{j,i}\,,\quad \bQ=\sum_{i,j=3'}^3 \ee^{i,j}\otimes \ee^{i',j'}\,, \quad \bF=\sum_{i,j,k,l=3'}^3 \Big(\sum_{a=3'}^3\beta^{ika}\beta^{jla}\Big)\ee^{i,j}\otimes \ee^{k,l}
\end{equation}
where $\ee^{i,j}$ is the elementary matrix with 1 at position $(i,j)$ and 0 elsewhere and $\beta^{ijk}$ is a totally antisymmetric tensor, whose non-zero entries are given in appendix~\ref{app:beta}. 
The matrices $\bP$ and $\bQ$ are the ones used to define Yangians of the classical simple Lie algebras series, while the matrix $\bF$ is typical to the $\fg_2$ Lie algebra. 

The tensor $\beta$ obeys the fundamental relation
\begin{equation}
\sum_{i,j=3'}^3 \beta^{ijk}\beta^{ij\ell} = 6\,\delta^{k,\ell}\,.
\end{equation}
To this totally antisymmetric tensor we associate the vector
\begin{equation}\label{eq: beta vec}
    \beta = \sum_{i,j,k=3'}^3 \beta^{ijk}  \, e^{i} \otimes e^{j} \otimes e^{k}\, ,
\end{equation}
where $e^i$, $i=3',..,3$ is the canonical $\CC^7$ basis.

Let $\bI=\sum_{i=3'}^3e^{i,i}$ be the identity matrix in $\CC^7$. 
The matrices $\bP, \bF, \bQ$ satisfy the following algebra
\begin{align}\label{eq: PFQalgebra}
    \bP^2 &= \bI\otimes\bI, \qquad \bF^2 = 6\bF, \qquad \bQ^2 = 7\bQ, \\
    \bP\, \bQ = \bQ\, \bP &= \bQ, \qquad \bP\, \bF = \bF\, \bP = - \bF, \qquad \bF\, \bQ = \bQ\, \bF = 0.
\end{align}
In addition to the usual transposition $(\cdot)^{\rm T}$, such that $\big(\ee^{i,j}\big)^{\rm T}=\ee^{j,i}$, we introduce the transposition $(\cdot)^{\rm t}$ defined as 
$\big(\ee^{i,j}\big)^{\rm t}=\ee^{j',i'}$. The two transpositions are related by
\begin{equation}
M^{\rm t}=V\,M^{\rm T}\,V\,,\qquad V= \sum_{i=-3}^3 \ee^{i,i'}\,.
\end{equation}
Note that we have 
\begin{equation}\label{eq:Vbeta}
(V\otimes V\otimes V)\, \beta=-\beta\,,\qquad \beta^{{\rm T}_{123}}\, (V\otimes V\otimes V)=\beta^{{\rm t}_{123}}=-\beta^{{\rm T}_{123}}\,,
\end{equation}
where 
$(\cdot)^{{\rm T}_{123}}$ (resp. $(\cdot)^{{\rm t}_{123}}$) 
is the transposition in $\CC^7\otimes \CC^7\otimes \CC^7$.

The matrices $\bP, \bF, \bQ$ have the additional properties
\begin{eqnarray}\label{eq:Ft}
&&\bP^{{\rm t}_1}=\bP^{{\rm t}_2}=\bQ\,,\quad \bQ^{{\rm t}_1}=\bQ^{{\rm t}_2}=\bP\,,\quad \bF^{{\rm t}_1}=\bF^{{\rm t}_2}=2\,\bI\otimes\bI-\bP-\bQ-\bF\,,\\
&& \label{eq: PFQrank}
    \mathrm{rank}\ \bP = 49, \qquad
    \mathrm{rank}\ \bF = 7, \qquad
    \mathrm{rank}\ \bQ = 1.
\end{eqnarray}
where $(\cdot)^{{\rm t}_1}$ (resp. $(\cdot)^{{\rm t}_2}$) is the transposition $(\cdot)^{\rm t}$ in the first (resp. second) $\CC^7$ space.

They act on the $\beta$ vector as\footnote{Due to the relation \eqref{eq:Vbeta}, these identities are also valid when replacing $(\cdot)^{\rm T}$ by $(\cdot)^{\rm t}$.}
\begin{equation}\label{eq:PQ-beta}
    \bP_{ab}\,\beta = -\beta\,,\quad \bQ_{ab}\,\beta=0\,,\quad  \beta^{{\rm T}_{123}}\,\bP_{ab} = -\beta^{{\rm T}_{123}}\,,\quad \beta^{{\rm T}_{123}}\,\bQ_{ab}=0\,,
\end{equation}
where $a$ and $b$ are two different integers in $\{1,2,3\}$. In the above equalities, $\bP_{ab}$ is the permutation operator $\bP$ acting in the $a^{th}$ and $b^{th}$ components of the tensor product, and acts trivially on the third component. This so-called auxiliary space notation is used throughout the paper.

Together with the vector $\beta$, we introduce the rank 1 projector
\begin{equation}\label{eq: Pbeta}
\Pi^\beta = \frac1{42}\,\beta\,\beta^{{\rm T}_{123}}= -\frac1{42}\,\beta\,\beta^{{\rm t}_{123}}\,,\quad \Pi^\beta\,\Pi^\beta=\Pi^\beta\,.
\end{equation}
Since $\Pi^\beta$ has rank 1, we have the following property
\begin{equation}
 \Pi^\beta_{123}\, A_{1234}\,\Pi^\beta_{123} = \frac1{42}\,\Big(\beta^{{\rm T}_{123}}_{123}\, A_{1234}\, \beta_{123}\Big)\,\Pi^\beta_{123}\,.
 \end{equation}
 The relations \eqref{eq:PQ-beta} imply that we have
\begin{equation}\label{eq: Pbeta perm}
 \Pi^\beta\,\bP_{ab}=\bP_{ab}\,\Pi^\beta= - \Pi^\beta\,,\qquad \Pi^\beta\,\bQ_{ab}=\bQ_{ab}\,\Pi^\beta=0\,,
\end{equation}
 where $a,b$ are two different indices in $\{1,2,3\}$.
 
 As additional relations, direct calculations show that
\begin{equation}
 \beta^{{\rm T}_{123}}_{123}\, \bP_{14}\, \beta_{123} = 6\,\bI_{4}\,,\qquad \beta^{{\rm T}_{123}}_{123}\, \bQ_{14}\, \beta_{123} = 6\,\bI_{4}\,,\qquad \beta^{{\rm T}_{123}}_{123}\, \bF_{14}\, \beta_{123} = 36\,\bI_{4}\,.
\end{equation}

\subsection{The $R$-matrix}

Fix a nonzero deformation parameter $c\in\CC^\times$.
The $Y(\fg_2)$ $R$-matrix is defined as \cite{O86}
\begin{equation}\label{eq: Rmatrix}
    R_{12}(u) = \bI_{12} + \frac{c}{u}\, \bP_{12} - \frac{c}{u + 4c}\,\bF_{12} - \frac{2c}{u+6c}\, \bQ_{12}.
\end{equation}
The properties of the matrices $\bP,\, \bQ,\,\bF$ ensure that the $R$-matrix \eqref{eq: Rmatrix} satisfies the following properties
\begin{itemize}
 \item {\it Regularity}
 \begin{equation}\label{eq: regR}
    \lim_{u\to0} u\,R_{12}(u) = c \, \bP_{12}\,.
 \end{equation}  
 
\item {\it Transposition symmetry} 
 \begin{equation}\label{eq: transp sym}
   R_{12}(u)^{{\rm t}_1} = R_{12}(u)^{{\rm t}_2}\,.
 \end{equation}

\item {\it Yang-Baxter equation}
 \begin{equation}\label{eq: YB}
R_{12}(u)\, R_{13}(u+w)\, R_{23}(w)=
R_{23}(w)\, R_{13}(u+w)\, R_{12}(u)\,,
\end{equation}
where subscripts of $R$-matrices indicate the indices of the spaces $\mathbb{C}^7$ where $R$ acts nontrivially.

\item {\it Symmetry}
 \begin{equation}\label{eq: symmetry}
  R_{12}(u) = R_{21}(u).
 \end{equation}

\item {\it Unitarity} \begin{equation}\label{eq: unitary}
  R_{12}(u)\, R_{12}(-u) = \frac{u^2-c^2}{u^2}\ 1 \otimes 1,
 \end{equation}

\item {\it Crossing unitarity}
 \begin{equation}\label{eq: cross unitary}
  R_{12}(u)^{{\rm t}_1}\, R_{12}(-u - 12c)^{{\rm t}_1} = 
  \frac{(u + 2c)(u + 5c)(u + 7c)(u + 10c)}{(u + 4c)(u + 6c)^2(u + 8c)}\ 1 \otimes 1,
 \end{equation}

\item {\it Crossing symmetry} 

 \begin{equation}\label{eq:spe-R}
  R_{12}(u)^{t_1} = \frac{u+2c}{u+4c}\frac{(u + 5c)(u + 7c)}{(u+6c)^2}\,R_{12}(u+6c)^{-1} ,
\end{equation}
This property is a consequence of the unitary relation and the expression of $F^{\rm t_{1}}$ given in \eqref{eq:Ft}.

\item {\it Neutrality} 
 \begin{equation}\label{eq:Neutrality}
  R^{ik;j\ell}(u) = 0, \qquad \mbox{if}\quad i+k\not=j+\ell\,,
 \end{equation}
 where the rational functions $R^{ik;j\ell}(u)$ are defined as follows
 \begin{equation*}
 R_{12}(u)=\sum_{i,j,k,\ell}
 R^{ik;j\ell}(u)\,\ee^{i,j}\otimes \ee^{k,\ell}\,.
 \end{equation*}
 This property is a consequence of 
 \eqref{eq:F-prop}.

\item {\it Permutation of order 3 } 
 \begin{equation}\label{eq: sigma3}
  P^\sigma_1 P^\sigma_2 R_{12}(u) = R_{12}(u) P^\sigma_1 P^\sigma_2 ,
 \end{equation}
 where $P^\sigma$ is a matrix representation of the order 3 permutation
 $\sigma=\begin{pmatrix} 3'&2'&1'&0&1&2&3\\ 1&3&2'&0&2&3'&1'\end{pmatrix}$.

\item {\it Cubic relation and $3$-form.} 
\begin{equation}\label{eq:cubicR}
\begin{split}
  &  \Pi^\beta\,  R_{i4}(u) R_{j4}(u+4c)R_{k4}(u+8c)  =  R_{i4}(u+8c) R_{j4}(u+4c)  R_{k4}(u)\, \Pi^\beta  \\
  &\qquad=\frac{(u+2c)(u+5c)(u+7c)(u+9c)}{(u+4c)(u+6c)(u+8c)^2}\, \Pi^\beta,
\end{split}
\end{equation}
where $\{i,j,k\}$ is any permutation of $\{1, 2, 3\}$ and the projector $\Pi^\beta$ defined in \eqref{eq: Pbeta} acts in the spaces 1, 2, 3.
\end{itemize}

Using the $R$-matrix, one can check that there is an alternative expression for $\Pi^\beta$:
\begin{equation}\label{eq: Pbeta-alt}
\begin{split}
    \Pi^\beta =\ & \frac{2}{189 c^2} \lim_{\epsilon \to 0} \epsilon^2\,R_{12}(-4c + \epsilon) R_{13}(-8c) R_{23}(-4c + \epsilon) \\ 
    =\ &\frac{2}{189} \bF_{12}\big(\bI_{123}-\frac18\bP_{13}+\frac{1}{4} \bF_{13}+\bQ_{13}\big)\bF_{23}.
\end{split}
\end{equation}

\subsection{The monodromy matrix}
The $R$-matrix allows us to define the extended Yangian $X(\mathfrak{g}_2)$ through the relation
\begin{equation}\label{eq:rtt}
    R_{12}(z-w)\,\bT_1(z)\,\bT_2(w) = \bT_2(w)\,\bT_1(z)\,R_{12}(z-w)\,,
\end{equation}
where the monodromy matrix  $\bT(z)$ is a $7\times 7$ matrix whose entries are generating functions for the extended Yangian generators:
\begin{equation}\label{eq:Texp}
\bT(z)=\sum_{i,j=-3}^3 T^{i,j}(z)\otimes e^{i,j}\,,\qquad T^{i,j}(z) = \delta^{i,j}\,\mathbf{1} +c\sum_{n=0}^\infty T^{i,j}_{[n]}\,z^{-n-1} \,.
\end{equation}
Here $z$ is a formal parameter.
Projecting the relation \eqref{eq:rtt} on a basic element $\ee^{i,j}\otimes \ee^{k,\ell}$, 
we get
\begin{equation}\label{eq:rtt2}
\begin{aligned}
\bigl[T^{i,j}(z),T^{k,\ell}(w)\bigr]
&= \frac{c}{z-w}
   \Bigl(
     T^{k,j}(w)\,T^{i,\ell}(z)
     - T^{k,j}(z)\,T^{i,\ell}(w)
   \Bigr) \\
&\quad + \frac{2c}{z-w+6c}\sum_{a=-3}^{3}
   \Bigl(
     \delta^{i,k'}\,T^{a,j}(z)\,T^{a',\ell}(w)
     - \delta^{j,\ell'}\,T^{k,a}(w)\,T^{i,a'}(z)
   \Bigr) \\
&\quad + \frac{c}{z-w+4c}\sum_{a,b=-3}^{3}
   \Bigl(
     F^{ik;ab}\,T^{a,j}(z)\,T^{b,\ell}(w)
     - F^{j\ell;ab}\,T^{k,b}(w)\,T^{i,a}(z)
   \Bigr),
\end{aligned}
\end{equation}
where we have written
\begin{equation}\label{eq:F-ten}
\bF=\sum_{i,j,k,\ell=-3}^3 F^{ik;j\ell}\,\ee^{i,j}\otimes \ee^{k,\ell}\,,\qquad F^{ik;j\ell}=
F^{j\ell;ik}=\sum_{a=-3}^3 \beta^{ika}\beta^{j\ell a}\,.
\end{equation}
The exchange relations of the generators $T^{i,j}_{[n]}$ are obtained through an expansion of the relation \eqref{eq:rtt2} in series in $z^{-1}$ and $w^{-1}$
In particular, the coefficient of $z^{-1}w^{-1}$ in \eqref{eq:rtt2} shows that the zero-modes  $T^{i,j}_{[0]}$  generate a $\fg_2$ Lie algebra together with a central element. Gathering the zero-modes in a matrix $\sT$, the commutation relations read
\begin{equation}
[\sT_1\,,\,\sT_2]=[\Omega_{12}\,,\,\sT_1]=[\sT_2\,,\,\Omega_{12}]\,,\qquad \Omega_{12}=\bI_{12}+\bP_{12}-\bF_{12}-2\,\bQ_{12}\,.
\end{equation}
The coefficient of $z^{-1}$ in \eqref{eq:rtt2} shows that the monodromy matrix is a representation of this $\fg_2$ Lie algebra
\begin{equation}
[\sT_1\,,\,\bT_2(w)]=[\bT_2(w)\,,\,\Omega_{12}]\,.
\end{equation}

Since the $R$-matrix is a representation of the monodromy matrix, the coefficient of $w^{-1}$ in \eqref{eq: YB} shows that the $\fg_2$ Lie algebra (in its 7-dimensional representation) commutes with $R(u)$:
\begin{equation}
\big[R_{12}(u)\,,\, \sT_1^{(7)}+\sT_2^{(7)}\big]=0.
\end{equation}
Using the exponential map, it shows that any element $U$ of the $G_2$ Lie group commutes with the $R$-matrix:
\begin{equation}
\big[R_{12}(u)\,,\, U_1^{(7)}\,U_2^{(7)}\big]=0.
\end{equation}
In particular, considering the Cartan generators $h_{\rt_1}$ and $h_{\rt_2}$ in the fundamental representation, see relations \eqref{eq:spnr}, we get that $K=\exp\big(\kappa_{\rt_1}\,h_{\rt_1}+\kappa_{\rt_2}\,h_{\rt_2}\big)$ commutes with $R(u)$ and can be used as a diagonal twist. Explicitly, we get 
\begin{equation}\label{eq:Kdiag}
    K = 
\mathrm{diag} \left( \chi_1^{-1}{\chi_2}^{-1}, {\chi_2}^{-1}, \chi_1^{-1}, 1,  \chi_1, \chi_2, \chi_1\chi_2\right), 
\end{equation}
where $\chi_1=\exp(\kappa_{\rt_1}-2\kappa_{\rt_2})$ and $\chi_2=
\exp(\kappa_{\rt_2}-\kappa_{\rt_1})$.

The extended Yangian admits several automorphisms and anti-automorphisms which are proved using the properties of the $R$-matrix:
\begin{itemize}
\item \textit{Rescaling:} For any formal series $f(z)\in 1+z^{-1}\CC[[z^{-1}]]$, the mapping $\mu_f:\ \bT(z)\mapsto f(z)\bT(z)$ is an automorphism,
\item \textit{Shift:} For any $a\in\CC$, the mapping $\tau_a:\ \bT(z)\,\mapsto\ \bT(z-a\,c)$ is an automorphism,
\item \textit{$G_2$ invariance:} For any $7\times7$ matrix $U$ belonging to the seven-dimensional representation of the Lie group $G_2$, $\bT(z)\,\mapsto\ U\,\bT(z)\,U^{-1}$ is an automorphism,
\item \textit{Sign:} The mapping $\bT(z)\,\mapsto\ \bT(-z)$ is an anti-automorphism,
\item \textit{Transposition:} The mapping $\bT(z)\,\mapsto\ \bT^{\rm t}(z)$ is an anti-automorphism,
\item \textit{Inverse:} The mapping $\bT(z)\,\mapsto\ \bT(z)^{-1}$ is an anti-automorphism.
\end{itemize}

\begin{defi}\label{def:Y}
The Yangian $Y(\fg_2)$ is the subalgebra of $X(\fg_2)$
consisting of all elements fixed by every rescaling
automorphism $\mu_f$, i.e.,
\[
    Y(\fg_2) = \bigl\{a\in X(\fg_2)\mid  \mu_f(a)=a \text{ for all } f(z)\in 1+z^{-1}\CC[[z^{-1}]]\bigr\}.
\]
\end{defi}

\subsection{Decomposition in $\fg_2$ representations}
The $R$-matrix corresponds to the tensor product of two fundamental $7$-dimensional representations of the Lie algebra $\fg_2$, which decomposes as:
\begin{equation}\label{eq:V7xV7}
    V_7 \otimes V_7 = V_{27} \oplus V_{14} \oplus V_7 \oplus V_1, 
\end{equation}
where the subscripts indicate the dimension of the representation.

The projectors on these irreducible representations are given by
\begin{align}\label{eq: projectors}
    \Pi^{(27)} &= \frac{1 + \bP}{2} - \frac{\bQ}{7},   
    &\Pi^{(1)} &= \frac{\bQ}{7}, \\  
    \Pi^{(14)} &= \frac{1 - \bP}{2} - \frac{\bF}{6},    
    &\Pi^{(7)} &= \frac{\bF}{6}.
\end{align}
They act on the $\beta$ vector as
\begin{align}\label{eq: projectors act on beta}
    \Pi^{(27)} \ \beta = 0, \qquad 
    \Pi^{(14)} \ \beta &= 0, \qquad 
    \Pi^{(1)} \ \beta = 0, \qquad      
    \Pi^{(7)} \ \beta = \beta.
\end{align}

In accordance with the decomposition \eqref{eq:V7xV7}, the $R$-matrix \eqref{eq: Rmatrix} has four different eigenvalues
 \begin{align}\label{eq: four e.v.}
   \lambda_1(u) &= 1 + \frac{c}{u} \quad \text{(multiplicity 27)}, \\
   \lambda_2(u) &= 1 - \frac{c}{u} \quad \text{(multiplicity 14)}, \\
   \lambda_3(u) &= 1 - \frac{c}{u} - \frac{6c}{u+4c}\quad \text{(multiplicity 7)},\\
   \lambda_4(u) &= 1 + \frac{c}{u} - \frac{14c}{u+6c}\quad \text{(multiplicity 1)},
 \end{align}
and can be rewritten as
\begin{equation}\label{eq: Rmatrix proj}
    R(u) =  \lambda_1(u)\, \Pi^{(27)} + \lambda_2(u)\, \Pi^{(14)} + \lambda_3(u)\, \Pi^{(7)} + \lambda_4(u)\, \Pi^{(1)}. 
\end{equation}

Remark also that in the context of $\fg_2$ representations, $\Pi^\beta$ is the projector on the unique $V_1$ representation occurring in the tensor product $V_7 \otimes V_7 \otimes V_7 $, as it can be seen from the tensor products \cite{dico}
\begin{equation}
V_7\otimes V_{14} = V_7 \oplus V_{27} \oplus V_{64}\,,\qquad
V_7\otimes V_{27} = V_7 \oplus V_{14} \oplus V_{27} \oplus V_{64}\oplus V_{77}\,.
\end{equation}

\section{The center of the extended Yangian $X(\fg_2)$\label{sect:center}}
We introduce three central elements in $X(\fg_2)$ and then show that each of them generates the whole center $ZX(\fg_2)$
of the extended Yangian $X(\fg_2)$.

\subsection{The quantum contraction $Z(z)$}

\begin{lemma}\label{lem: unitary center}
The element $Z(z)$ defined by
\begin{equation}\label{eq: c1 center}
    \bQ_{12}\ \bT_2^{-1}(z+12c)\, \bT_1^{\rm t}(z ) = \bT_1^{\rm t}(z) \bT^{-1}_2(z+12c)\, \bQ_{12} = Z(z)\, \bQ_{12},
\end{equation}
\begin{equation}\label{eq: unitary center}
  \bT(z)^{\rm t}\, \big(\bT^{-1}(z+12c)\big)^{\rm t} = \big(\bT^{-1}(z+12c)\big)^{\rm t}\, \bT(z)^{\rm t} = Z(z)\, \bI.
\end{equation}
is a scalar operator and belongs to the center of $X(\fg_2)$.
\end{lemma}

\begin{proof}
Starting from the relation \eqref{eq:rtt}, we get
\begin{equation}
    \big(R_{12}^{{\rm t}_1}(u)\big)^{-1}\,\bT^{-1}_2(w)\,\bT^{\rm t}_1(z) = \bT^{\rm t}_1(z)\,\bT^{-1}_2(w)\,\big(R_{12}^{{\rm t}_1}(u)\big)^{-1}\,.
\end{equation}
Then, using the crossing unitarity \eqref{eq: cross unitary} and setting $w=z+12c+\epsilon$,
the residue at \(\epsilon=0\) leads to \eqref{eq: c1 center}.

Since $\bQ$ is a rank 1 matrix, it proves that $Z(z)$ is a scalar in the auxiliary spaces 1 and 2.
Moreover, taking the trace in space 1 and using the  property $\bQ\,M_2=\bQ\,M_1^{\rm t}$ and $M_2\,\bQ=M_1^{\rm t}\,\bQ$, valid for all $M\in{\rm End}(\CC^7)$, we get the expression \eqref{eq: unitary center}.

Now, from the relation \eqref{eq:rtt} and the properties \eqref{eq: unitary} and \eqref{eq: cross unitary} of the $R$-matrix, we get that 
    \begin{equation}\label{eq:prf-c1}
    \begin{split}
        Z(z)\,\bT_2(w) =& \frac1{n(u)}\,\bT_2(w)\,\Big(R^{{\rm t}_1}_{12}(u)\,\bT^{\rm t}_1(z) \big(\bT^{-1}_1(z+12c)\big)^{\rm t}\,
        R^{{\rm t}_1}_{12}(-u-12c)\Big)\\
        =& \frac1{n(u)}\,\bT_2(w)\,\Big(R^{{\rm t}_1}_{12}(u)\,R^{{\rm t}_1}_{12}(-u-12c)\Big)Z(z)=\bT_2(w)\,Z(z)\,,
    \end{split}
    \end{equation}
where $u=z-w$ and $n(u)$ is the normalisation function in the crossing unitarity \eqref{eq: cross unitary}.
In the last line of \eqref{eq:prf-c1}, we have used the fact that $\bT_1(z)^{\rm t} \big(\bT^{-1}_1(z+12c)\big)^{\rm t}$ is a scalar times unity matrix.
\end{proof}
The element $Z(z)$ plays the role of the quantum contraction in the extended Yangian $X(\fg_2)$.

Note that taking the representation $\bT_1(z)=R_{12}(z)$, relation \eqref{eq: unitary center} reproduces the crossing symmetry property \eqref{eq: cross unitary} with an evaluated value for $Z(z)$.

\subsection{The quantum determinant $C(z)$}

\begin{lemma}\label{lem: c2 center}
The element $C(z)$ defined by
\begin{equation}\label{eq: c2 center}
    Q_{12}\, \bT_1(z)\, \bT_2(z + 6c) = \bT_2(z + 6c) \bT_1(z)\, \bQ_{12} = C(z)\, \bQ_{12},
\end{equation}
\begin{equation}\label{eq: c2 center bis}
    Q_{12}\, \bT_2(z)\, \bT_1(z + 6c) = \bT_1(z + 6c) \bT_2(z)\, \bQ_{12} = C(z)\, \bQ_{12},
\end{equation}
\begin{equation}\label{eq: c2 center ter}
    \bT(z)^{\rm t}\, \bT(z + 6c) = \bT(z + 6c) \,\bT(z)^{\rm t} = C(z)\, \bI  
\end{equation}
is a scalar and belongs to the center of $X(\fg_2)$.
\end{lemma}
\begin{proof}
Taking the residue at $z-w=-6c$, we get relations \eqref{eq: c2 center} and \eqref{eq: c2 center bis}.
    $\bQ$ projecting on a one-dimensional space, these relations show that $C(z)$ is a scalar. Then, taking the trace in the space 1, we get \eqref{eq: c2 center ter}. 
    
It remains to show that $C(z)$ is central. It is obtained from the direct calculation starting from \eqref{eq: c2 center ter}:
\begin{equation*}
\begin{split}
C(z)\,\bT_2(w) &= \bT^{\rm t}_1(z)\, \bT_1(z + 6c)\, \bT_2(w)
= \bT^{\rm t}_1(z)\, R^{-1}_{12}(u+6c)\, \bT_2(w)\bT_1(z + 6c)R_{12}(u+6c)\\
&= \frac{u+4c}{u+2c}\frac{(u+6c)^2}{(u+5c)(u+7c)}\,\bT^{\rm t}_1(z)\, R^{{\rm t}_1}_{12}(u)\, \bT_2(w)\bT_1(z + 6c)R_{12}(u+6c)\\
&= \frac{u+4c}{u+2c}\frac{(u+6c)^2}{(u+5c)(u+7c)}\,\bT_2(w) R^{{\rm t}_1}_{12}(u)\,\bT^{\rm t}_1(z)\, \bT_1(z + 6c)R_{12}(u+6c)\\
&= \frac{u+4c}{u+2c}\frac{(u+6c)^2}{(u+5c)(u+7c)}\,\bT_2(w) R^{{\rm t}_1}_{12}(u)\,R_{12}(u+6c)\,C(z)\\
&=  \bT_2(w)\, C(z)\,,  
\end{split}
\end{equation*}
where $u$ stands for $z-w$, and we have used the relation \eqref{eq:spe-R}.
\end{proof}
The element $C(z)$ plays the role of the quantum determinant for the extended Yangian $X(\fg_2)$. 

Taking the representation $\bT_1(z)=R_{12}(z)$, the relation \eqref{eq: c2 center ter} reproduces the special relation \eqref{eq:spe-R}
 with an evaluated value for $C(z)$.

\subsection{The $3$-form central element $\Gamma(z)$}

\begin{lemma}
The element $\Gamma(z)$ defined by
\begin{equation}\label{eq: c3 center}
    \Pi^\beta \ \bT_1(z)\, \bT_2(z + 4c)\, \bT_3(z + 8c)\  = 
    \ \bT_3(z + 8c)\, \bT_2(z + 4c)\, \bT_1(z)\ \Pi^\beta
    = \Gamma(z)\ \Pi^\beta,
\end{equation}
is a scalar and belongs to the center of $X(\fg_2)$.

Moreover, due to \eqref{eq: Pbeta perm}
\begin{equation}
    \Pi^\beta\, \bT_a(z)\, \bT_b(z + 4c)\, \bT_d(z + 8c) = 
    \bT_a(z + 8c)\, \bT_b(z + 4c)\, \bT_d(z)\ \Pi^\beta =
    \Gamma(z)\, \Pi^\beta,
\end{equation}
where $\{a,b,d\}$ is any permutation of $\{1, 2, 3\}$.
\end{lemma}

\begin{proof}
Since $\Pi^\beta$ is a rank 1 projector, relation \eqref{eq: c3 center}
shows that $\Gamma(z)$ is a scalar operator.

Considering the limit 
\begin{equation}
\begin{split}
\Pi^\beta\ \Gamma(z)= \frac{2}{189 c^{2}} \lim_{\epsilon\to 0}\Big(&\epsilon^2\,R_{12}(-4c + \epsilon) R_{13}(-8c +2\epsilon) R_{23}(-4c + \epsilon)\\
     & \times \bT_1(z+ \epsilon)\, \bT_2(z + 4c)\, \bT_3(z + 8c-\epsilon)\Big)
\end{split}
\end{equation}
and using the Yang--Baxter equation, we get that 
\begin{equation}
\begin{split}
&\Pi^\beta_{123}\ \Gamma(z)\, \bT_4(w) = \Pi^\beta_{123}\,\mathbb{T}(w;u)\,\Gamma(z)
\end{split}
\end{equation}
where $u=z-w$ and
\begin{equation}
\mathbb{T}(w;u)=R_{34}^{-1}(u+8c)R^{-1}_{24}(u+4c)R^{-1}_{14}(u)\,\bT_4(w)\,R_{14}(u)R_{24}(u+4c)R_{34}(u+8c)\,.
\end{equation}
Now, using relation \eqref{eq:cubicR}, we get that
\begin{equation}
\begin{split}
 \Pi^\beta_{123}\,\mathbb{T}(w;u) =\ & \frac{(u+4c)(u+6c)(u+8c)^2}{(u+2c)(u+5c)(u+7c)(u+9c)}\,\bT_4(w)\,\Pi^\beta_{123}\,R_{14}(u)R_{24}(u+4c)R_{34}(u+8c)
 \\
    =\ & \bT_4(w)\,\Pi^\beta \,, 
\end{split}
\end{equation}
which completes the proof.
\end{proof}

Note that the relation \eqref{eq: c3 center} have been found in \cite{CWY18} in the context of  four-dimensional gauge theories approach to integrability.

As for the other central elements, the relation \eqref{eq:cubicR} can be viewed as a representation of the relation \eqref{eq: c3 center}, with $\bT_1(z)$ represented by $R_{14}(z)$ and an evaluated value for the central element $\Gamma(z)$.

\subsection{Determination of the center of $X(\fg_2)$}
We first exhibit different relations between the central elements $Z(z)$, $C(z)$ and $\Gamma(z)$, and then prove that these elements generate the whole center.

\begin{prop}
 The central elements $Z(z)$, $C(z)$ and $\Gamma(z)$ are all related:
\begin{eqnarray}
&& \label{eq:c1c2}
    Z(z)=\frac{C(z) }{C(z + 6c) }\,,\\
&& \label{eq:c2c3} \Gamma(z)\, \Gamma(z + 6c) = C(z) \,C(z + 4c)\, C(z + 8c). 
\end{eqnarray}
\end{prop}

\begin{proof}
Relation \eqref{eq:c1c2} is a direct consequence of the relations \eqref{eq: c2 center ter} and 
\begin{equation}
    \frac\bI{C(z)} = \bT(z)^{-1}(\bT(z+6c)^{-1})^t.
 \end{equation}
The latter is proven analogously to  \eqref{eq: c2 center ter}.

To prove relation \eqref{eq:c2c3}, we observe that the expression $\Pi^\beta=\frac1{42}\beta\beta^T$ implies that $(\Pi^\beta)^{\rm T}=\Pi^\beta$. Moreover, since $\Gamma(z)$ is scalar, $(\Gamma(z)\, \Pi^\beta)^{\rm T}=\Gamma(z)\, \Pi^\beta$, so that we get the alternative expressions 
\begin{equation}\label{eq: c3 center bis}
 \bT^t_1(z)\, \bT^t_2(z + 4c)\, \bT^t_3(z + 8c)\  \Pi^\beta= 
\Pi^\beta   \ \bT^t_3(z + 8c)\, \bT^t_2(z + 4c)\, \bT^t_1(z)\ 
    = \Gamma(z)\, \Pi^\beta\,.
\end{equation}
They lead to
\begin{equation*}
\begin{split}
\Gamma(z+6c)\,\Gamma(z)\,\Pi_{123}^{\beta}
&= \bT_3(z+14c)\,\bT_2(z+10c)\,\bT_1(z+6c)\, \Pi_{123}^{\beta}\, \Gamma(z) \\
&= \bT_3(z+14c)\,\bT_2(z+10c)\, \bT_1(z+6c)
  \,\bT_1^{\rm t}(z) \bT_2^{\rm t}(z+4c)\,\bT_3^{\rm t}(z+8c)\, \Pi_{123}^{\beta} \\
&= C(z)\,\bT_3(z+14c)\, \bT_2(z+10c)\,\bT_2^{\rm t}(z+4c)\, \bT_3^{\rm t}(z+8c)\,\Pi_{123}^{\beta} \\
&= C(z)\,C(z+4c)\,C(z+8c)\,\Pi_{123}^{\beta},                                            
\end{split}
\end{equation*}
where we used expression \eqref{eq: c2 center ter} for $C(z)$. 
\end{proof}
The formula \eqref{eq:c1c2} plays the role of a quantum Liouville formula for the extended Yangian $X(\fg_2)$.
\begin{coro}
The coefficients of the series $Z(z)$, $C(z)$, and $\Gamma(z)$
generate the same subalgebra in the center of $X(\fg_2)$.
 \end{coro}

\begin{proof}
Since both $Z(z)$ and $C(z)$ are series in $\frac1z$ starting with 1, the relation \eqref{eq:c1c2} can be inverted.
Indeed, expanding $C(z)=1+\sum_{n=0}^\infty z^{-n-1}\,C_{[n]}$ and $Z(z)=1+\sum_{n=0}^\infty z^{-n-1}\,Z_{[n]}$,  the relation \eqref{eq:c1c2} allows to express all $C_{[n]}$, $n=0,1,2,...$ in term of
the  $Z_{[m]}$, $m=0,1,2,...$, and vice-versa,
showing that $Z(z)$ and $C(z)$ generate the same subalgebra in the center. 

Similarly, the relation \eqref{eq:c2c3} allows to express all $C_{[n]}$, $n=0,1,2,...$ in term of
the  $\Gamma_{[m]}$, $m=0,1,2,...$, and vice-versa. Hence, they also generate the same subalgebra.
\end{proof}

\begin{thm}
The coefficients of each of the central elements $Z(z)$, $C(z)$ or $\Gamma(z)$ generate the whole center of $X(\mathfrak{g}_2)$. We have the decomposition
\begin{equation}
X(\mathfrak{g}_2)=ZX(\mathfrak{g}_2)\otimes Y(\mathfrak{g}_2)
\end{equation}
and the center of $Y(\fg_2)$ is trivial.
\end{thm}
\begin{proof}
Since we know that the three central elements generate the same subalgebra in the center, it is enough to prove this property for $C(z)$.
The proof follows the one  done for the Yangian $Y(\fs\fo_n)$ \cite{AMR06}. 
Here, we summarize the arguments, and refer to \cite{AMR06} for more details. We write 
\begin{equation}
C(z)=D(z)\,D(z+6c)\,,\qquad D(z) = 1 +\sum_{n=0}^{\infty} z^{-n-1}\,D_{[n]}.
\end{equation}
Under the rescaling automorphisms $\mu_f$, we have $D(z)\mapsto f(z)\,D(z)$ so that, according to the definition \ref{def:Y}, $\tau^{ij}(z)=D(z)^{-1}\,t^{ij}(z)$ defines elements of the Yangian $Y(\fg_2)$.

We introduce two filtrations of the extended Yangian $X(\fg_2)$, given by the degrees $\deg_1$ and $\deg_2$, such that $\deg_1(T^{i,j}_{[n]})=n+1$ and $\deg_2(T^{i,j}_{[n]})=n$, $n\geq0$. We denote 
$\tilde t^{i,j}_{[n]}$ the generators of the graded $\gr_1X(\fg_2)$:
$T^{i,j}_{[n]}\mapsto \tilde t^{i,j}_{[n]}$, and $\bar t^{i,j}_{[n]}$ the ones of  the graded algebra $\gr_2X(\fg_2)$: $T^{i,j}_{[n]}\mapsto  \bar t^{i,j}_{[n]}$.

Looking at the coefficient of $u^{-n-1}v^{-m-1}$ in the commutation relations \eqref{eq:rtt2} and projecting on the highest degree terms, one 
gets
\begin{equation}\label{eq: mode explansion graded}
\begin{split}
\big[\tilde t^{i,j}_{[n]}\,,\,\tilde t^{k,\ell}_{[m]}\big]=\ &0\,,\qquad \text{for } \gr_1X(\fg_2)\,,\\
\big[ \bar t^{i,j}_{[n]}\,,\,\bar t^{k,\ell}_{[m]}\big]=\  &{-}\, \Big(\delta^{kj}\,\bar t^{i,\ell}_{[m+n]}- \bar t^{k,j}_{[m+n]}\,\delta^{i,\ell} \Big)  
+ {2}\,\Big( \delta^{i,k'}\,\bar t^{\ell',j}_{[m+n]}\,- \delta^{j,\ell'}\,\bar t^{i,k'}_{[m+n]} \Big) \\
&+ \,\sum_{a=3'}^3\Big( F^{a\ell;ik}\,\bar t^{a,j}_{[m+n]}- F^{ak;j\ell}\,\bar t^{i,a}_{[m+n]}\Big) \,,
\qquad \text{for } \gr_2X(\fg_2)
\end{split}
\end{equation}
The relation \eqref{eq: c2 center ter} leads to the following relation in $\gr_2X(\fg_2)$
\begin{equation}\label{eq: c2 center graded}
 c\,\big( \bar t^{i,j'}_{[n]}+\bar t^{j,i'}_{[n]} \big)= \delta^{ij}\,\bar C_{[n]}\,.
\end{equation}
Moreover, in component, the relation \eqref{eq: c3 center} reads
\begin{equation}
    \sum_{-3\leq a,b,d\leq 3}\beta_{abd}\,t^{aj}(z)\,t^{bk}(z+4c)\,t^{d\ell}(z + 8c)= \Gamma(z) \beta_{jk\ell}
\end{equation}
which in $\gr_2X(\fg_2)$ leads to 
\begin{equation}\label{eq: c3 center graded} 
   c \sum_{-3\leq a\leq 3}\Big(\beta_{ak\ell}\,\bar t^{aj}_{[n]}+\beta_{ja\ell}\,\bar t^{ak}_{[n]}+\beta_{jka}\,\bar t^{a\ell}_{[n]}\Big)= \beta_{jk\ell}\,\bar \Gamma_{[n]} \,.
\end{equation}
Similarly, the image $\bar\tau_{[n]}^{ij}$ of $\tau_{[n]}^{ij}$ in the
degree-$n$ component of $\gr_2Y(\fg_2)$ satisfies the same commutation relations \eqref{eq: mode explansion graded} and the two graded relations \eqref{eq: c2 center graded} and \eqref{eq: c3 center graded} with zero right-hand sides.
This allow to recover the defining relations of the polynomial loop algebra $U(\fg_2[x])$.

Then, the proof follows the same steps as in \cite{AMR06}, with now $\gr_2Y(\fg_2)$ isomorphic\footnote{Injectivity of the morphism can be checked as in \cite{AMR06}.} to the polynomial loop algebra $U(\fg_2[x])$.
In particular, since $U(\fg_2[x])$ has a trivial center, it allows to show that $Y(\fg_2)$ has also a trivial center and implies that $C(z)$ generates the center of $X(\fg_2)$.
\end{proof}

\begin{rmk}\label{rem: center}
Analogous results were established for type $A$ in \cite[Theorem~2.13 and Proposition~2.16]{MNO96} and for types $B$, $C$ and $D$ in \cite[Theorem~3.1 and Corollary~3.9]{AMR06}.
The tensor product decomposition of the extended Yangian and the triviality of the center of the Yangian were established for arbitrary simple Lie algebras by Wendlandt \cite[Corollary~6.6, Theorem~7.3 and Proposition~7.6]{W18}.
In the present work, we give a sketch of the proof in the $\fg_2$ case and show that the coefficients of each of the three series $Z(z)$, $C(z)$ and $\Gamma(z)$ generate the whole center of $X(\fg_2)$.
\end{rmk}

\begin{coro}
The Yangian $\YR(\fg_2)$ is the quotient of the extended Yangian $X(\fg_2)$ by the ideal generated by the relation $C(z)=\mathbf{1}$.

Equivalently, the Yangian $\YR(\fg_2)$ is generated by the 
matrix entries  $\ta^{i,j}(z)$ of the monodromy matrix 
$\bta(z)=\sum_{i,j=3'}^3\ta^{i,j}(z)\otimes e^{i,j}$ subjected  to the relations
\begin{equation}\label{eq:rtt3}
\begin{split}
\Big[ \ta^{i,j}(z)\,,\,\ta^{k,\ell}(w)\Big]=\ &\frac{c}{z-w}\Big( \ta^{k,j}(w)\,\ta^{i,\ell}(z)-
\ta^{k,j}(z)\,\ta^{i,\ell}(w) \Big) \\
&+ \frac{2c}{z-w+6c}\,\sum_{a=3'}^3\Big( \delta^{i,k'}\,\ta^{a,j}(z)\,\ta^{a',\ell}(w)- 
\delta^{j,\ell'}\,\ta^{k,a}(w)\,\ta^{i,a'}(z) \Big) \\
&+ \frac{c}{z-w+4c}\,\sum_{a,b=3'}^3\Big( F^{ik;ab}\,\ta^{a,j}(z)\,\ta^{b,\ell}(w)- 
F^{j\ell;ab}\,\ta^{k,b}(w)\,\ta^{i,a}(z) \Big) \,,
\end{split}
\end{equation}
\begin{equation}\label{eq:C=1}
\sum_{k=3'}^3\ta^{k,i}(z-6c)\,\ta^{k',j'}(z) = \delta^{i,j}.
\end{equation}
\end{coro}
\begin{proof}  Same proof as in \cite{AMR06} with the Lie algebra $\fa$ replaced by $\fg_2$. 
\end{proof}  

To lighten the use of the relations \eqref{eq:rtt3} below we will denote this 
relation corresponding to the indices $i,j,k,\ell$  as 
$\Rel{ij;k\ell}$.  
Assign to the monodromy entries $t^{i,j}(z)$ two degrees $\dem$ and $\dep$ 
defined by equalities
\begin{equation}\label{eq:mat-deg}
\dem\big(t^{i,j}(z)\big)=i-j\,,\qquad \dep\big(t^{i,j}(z)\big)=i+j\,. 
\end{equation}
Due to the property \eqref{eq:F-prop} of the tensor $F^{ik;j\ell}$ all the terms 
in the $RTT$ relation \eqref{eq:rtt3} have the same degrees $\dem$ or $\dep$:
\begin{equation*}
\dem\Big(\Rel{ij;k\ell}\Big)=i-j+k-\ell,\qquad \dep\Big(\Rel{ij;k\ell}\Big)=i+j+k+\ell\,.
\end{equation*}
We will use this property of the $RTT$ relation rewriting them in terms of the 
Gaussian coordinates in the next section.

\section{Gaussian decomposition of $\YR(\fg_2)$\label{sect:gauss}}

Now that we have established a presentation of $\YR(\fg_2)$ using the $R$-matrix and the relation $C(z)=\mathbf{1}$, one can look for its Gauss decomposition
\begin{equation}\label{eq:GC1}
\bta(z) = \mathbf{F}(z)\,\mathbf{K}(z)\,\mathbf{E}(z)\,,
\end{equation}
where $\mathbf{E}(z)$ (resp. $\mathbf{F}(z)$) is a lower  (resp. upper) triangular matrix with 1 on the diagonal ($\eE^{i,i}(z)=\fF^{i,i}(z)=\mathbf{1}$), and $\mathbf{K}(z)$ is diagonal:
\begin{equation}\label{eq:GC2}
\mathbf{E}(z) = \sum_{3'\leq i\leq j\leq3} \eE^{i,j}(z)\,\ee^{j,i}\,,\quad 
\mathbf{F}(z) = \sum_{3'\leq i\leq j\leq3} \fF^{j,i}(z)\,\ee^{i,j}\,,\quad 
\mathbf{K}(z) = \sum_{i=3'}^3 k^i(z)\,\ee^{i,i}\,.
\end{equation}
In the last formula of \eqref{eq:GC2} the upper index of the diagonal 
Gaussian coordinate $k^i(z)$ 
should not be confused with $i$-th power. If we need to take power $a$ of the diagonal 
Gaussian coordinate $k^i(z)$ we will write $k^i(z)^a$. 

According to the expansion of the monodromy entries \eqref{eq:Texp}
and the same expansion for its entries, the Gaussian coordinates 
will have the expansions 
\begin{equation}\label{eq:GCexp}
\eE^{i,j}(z)=c\sum_{n\geq 0}\eE^{i,j}_{[n]}\,z^{-n-1},\quad 
\fF^{j,i}(z)=c\sum_{n\geq 0}\fF^{j,i}_{[n]}\,z^{-n-1},\quad 
k^{j}(z)=\mathbf{1}+c\sum_{n\geq 0}k^{j}_{[n]}\,z^{-n-1}\,.
\end{equation}

The degree $\dem(t^{i,j}(z))$ 
of the monodromy entries \eqref{eq:mat-deg}
induces the degree of the  Gaussian coordinates 
\begin{equation}\label{eq:GC-deg}
 \dem\big(\eE^{i,j}(z)\big)=j-i>0,\quad 
\dem\big(\fF^{j,i}(z)\big)=i-j<0,\quad \dem\big(k^{j}(z)\big)=0\,. 
\end{equation}
The second degree $\dep$ cannot be extended to the Gaussian coordinates.

We call any monomial composed from the Gaussian coordinates \eqref{eq:GC2} 
{\sl normal ordered} if the Gaussian coordinates $\fF^{j,i}(z)$ precede the diagonal Gaussian 
coordinates $k^j(u)$, and the latter precede $\eE^{i,j}(w)$. For the Yangian $\YR(\fg)$ associated 
to any Lie algebra $\fg$ of the classical series this normal ordering was 
explored in \cite{JLM17}. It was 
used to prove that $\YR(\fg)$ is generated by the modes of the simple root Gaussian coordinates
and is isomorphic to the Yangian $\YD(\fg)$ in its Drinfeld's new realization \cite{Dnew}. 
The possibility to introduce such a normal ordering in the Yangian algebra $\YD(\fg)$ 
 was proved in \cite{L93,FT18} which provides existence of the PBW basis in the Yangian
$\YD(\fg)$. 

In terms of the Gaussian coordinates 
the off-diagonal elements of monodromy matrix $\bta(z)$ for $i<j$ are
\begin{equation}\label{eq:GC3}
\begin{split}
t^{i,j}(z)&=\fF^{j,i}(z)\,k^j(z)+\sum_{m=j+1}^3\fF^{m,i}(z)\,k^m(z)\,\eE^{j,m}(z)\,,\\
t^{j,i}(z)&=k^j(z)\,\eE^{i,j}(z)+\sum_{m=j+1}^3\fF^{m,j}(z)\,k^m(z)\,\eE^{i,m}(z)\,,
\end{split}
\end{equation}
while the diagonal entries for $j=3',\ldots,3$ are 
\begin{equation}\label{eq:GC4}
t^{j,j}(z)=k^j(z)+\sum_{m=j+1}^3\fF^{m,j}(z)\,k^m(z)\,\eE^{j,m}(z)\,. 
\end{equation}
Note that the expressions of the monodromy entries in terms of the Gaussian coordinates 
\eqref{eq:GC3} and \eqref{eq:GC4} are all normal ordered.

It follows from \eqref{eq:GC4} and the expansion \eqref{eq:Texp}
that the formal series $k_j(z)$ are invertible as formal series in $z^{-1}$. This implies  
the existence of the Gaussian decomposition for the inverted monodromy matrix $\bta(z)^{-1}$ as a formal series in $z^{-1}$  
\begin{equation}\label{eq:GC5}
\bta(z)^{-1} = \mathbf{E}(z)^{-1}\,\mathbf{K}(z)^{-1}\,\mathbf{F}(z)^{-1}\,.
\end{equation}
The inverted matrices in the decomposition \eqref{eq:GC5} have the 
Gaussian coordinates ($\teE^{i,i}(z)=\tfF^{i,i}(z)=\mathbf{1}$)
\begin{equation}\label{eq:GC6}
\mathbf{E}(z)^{-1} = \sum_{3'\leq i\leq j\leq3} \teE^{i,j}(z)\,\ee^{j,i}\,,\quad 
\mathbf{F}(z)^{-1} = \sum_{3'\leq i\leq j\leq3} \tfF^{j,i}(z)\,\ee^{i,j}\,,\quad 
\mathbf{K}(z)^{-1} = \sum_{i=3'}^3 k^i(z)^{-1}\,\ee^{i,i}\,,
\end{equation}
where for $3'\leq i<j\leq 3$ 
\begin{equation}\label{eq:GC7}
\begin{split}
\teE^{i,j}(z)&=\sum_{a=0}^{j-i-1}(-1)^{a+1}\sum_{j>i_a>\cdots>i_1>i}
\eE^{i_a,j}(z)\,\eE^{i_{a-1},i_a}(z)\cdots\eE^{i_{1},i_2}(z)\,\eE^{i,i_1}(z)\,,\\
\tfF^{j,i}(z)&=\sum_{a=0}^{j-i-1}(-1)^{a+1}\sum_{j>i_a>\cdots>i_1>i}
\fF^{i_1,i}(z)\,\fF^{i_{2},i_1}(z)\cdots\fF^{i_{a},i_{a-1}}(z)\,\fF^{j,i_a}(z)\,.
\end{split}
\end{equation}

Denote by $\hat\bta(z)=\big(\bta(z)^{-1}\big)^{\rm t}$ the transposed inverse 
monodromy matrix in the Yangian $\YR(\fg_2)$. The monodromy entries $\hat\bta^{i,j}(z)$
in terms of the Gaussian coordinates for $i<j$ are 
\begin{equation}\label{eq:GC8}
\begin{split}
\hat t^{i,j}(z)&=k^{j'}(z)^{-1}\,\tfF^{i',j'}(z)+
\sum_{m=j+1}^{3}\teE^{m',j'}(z)\,k^{m'}(z)^{-1}\,\tfF^{i',m'}(z)\,,\\
\hat t^{j,i}(z)&=\teE^{j',i'}(z)\,k^{j'}(z)^{-1}+\sum_{m=j+1}^3
\teE^{m',i'}(z)\,k^{m'}(z)^{-1}\,\tfF^{j',m'}(z)\,,
\end{split}
\end{equation}
while the diagonal entries for $j=3',\ldots,3$ are 
\begin{equation}\label{eq:GC9}
\hat t^{j,j}(z)=k^{j'}(z)^{-1}+\sum_{m=j+1}^3\teE^{m',j'}(z)\,k^{m'}(z)^{-1}\,\tfF^{j',m'}(z)\,. 
\end{equation}
The symmetry relation \eqref{eq:C=1} takes the form 
\begin{equation}\label{eq:GC10}
t^{i,j}(z-6c)=\hat t^{i,j}(z)
\end{equation}
which can be resolved starting from $i=j=3$ and using the commutation relations 
\eqref{eq:rtt3} rewritten in the form of a normal ordering rule for the Gaussian coordinates.
Note that expressions of the inverse-transpose monodromy entries $\hat t^{i,j}(z)$
 are not normal ordered and to
resolve the symmetry relation \eqref{eq:GC10} in terms of the Gaussian coordinates we first
have to normal order the r.h.s. of the expressions \eqref{eq:GC8} and \eqref{eq:GC9}.
This was done for the algebra $\fg=\fg\fl_n$ in \cite{LPRS18} and for 
$\fg$ of the classical series in \cite{LP1}. 

We will systematically use the notations
for the homogeneous rational functions $g(u,v)$, $h_a(u,v)$, and $f_a(u,v)$, $a\in\CC$ 
given by equalities 
\begin{equation}\label{eq:ghf-fun}
g(z,w)=\frac{c}{z-w},\quad h_a(z,w)=a+g(z,w)^{-1},\quad f_a(z,w)=h_a(z,w)\,g(z,w)=
\frac{z-w+a\,c}{z-w}\,.
\end{equation}
For $a=1$ we use the short notation $f_1(z,w)=f(z,w)$ and 
$h_1(z,w)=h(z,w)$. 

Now, we formulate the main statement of this section. 
\begin{thm}\label{thm:main}
The Yangian $\YR(\fg_2)$ is generated by the Gaussian 
coordinates  $\eE^{i,i+1}(z)$,  $\fF^{i+1,i}(z)$, and $k^{i+1}(z)$ for $i=1,2$. 
The relations between these generating series are given in the propositions~\ref{pr:nor-ord}
and \ref{pr:Ser-rel}.
\end{thm}
\begin{proof}
Let $\cS^F_\ell(A)=\big[\fF^{\ell+1,\ell}_{[0]},A\big]$ and 
$\cS^E_\ell(A)=\big[\eE^{\ell,\ell+1}_{[0]},A\big]$ for $\ell=1,2$
be a set of the screening operators. 
The statement of the theorem follows from the possibility to find explicit expressions for all 
 Gaussian coordinates in terms of generating ones and 
 screening operators acting on them.
 For the simple root generating series $\eE^{i,i+1}(z)$, $\fF^{i+1,i}(z)$, and $k^i(z)$ 
 such that  $i=3',2',1',0$ these relations are shown in the 
 proposition~\ref{pr:GC-rel}. 

We separate the relations between generating Gaussian coordinates 
in two different statements because of their different meaning. 
The relations of the proposition~\ref{pr:nor-ord} 
allow to present arbitrary product of the generating Gaussian coordinates in a normal 
ordered form, when the Gaussian coordinates $\fF^{i_1+1,i_1}(z_1)$ precede 
diagonal coordinate $k^{i_2+1}(z_2)$, and the latter precede $\eE^{i_3,i_3+1}(z_3)$ for 
any $i_1,i_2,i_3\in\{1,2\}$ and generic formal parameters $z_1,z_2,z_3$. 
By the proposition~\ref{pr:GC-rel} and the statement of this theorem
this normal ordering can be extended to any product 
of monodromy entries. We call the relations proved in the proposition~\ref{pr:Ser-rel} the Serre type 
relations. They include the Serre relations for  $\fF^{2,1}(z)$, $\fF^{3,2}(w)$ and 
the Serre relations for
$\eE^{1,2}(z)$, $\eE^{2,3}(w)$ as well as relations between  simple root 
Gaussian coordinates $\eE^{i,i+1}(z)$ and between $\fF^{i+1,i}(z)$ for $i\in\{1,2\}$. 
Serre type relations control  the growth of Cartan-Weyl type generators in the 
Yangian $\YR(\fg_2)$.  

We  perform the proof of this theorem by exploring the $RTT$ commutation relations, the
expansion of the monodromy entries $t^{i,j}(z)=\delta^{i,j}+c\sum_{n\geq 0}t^{i,j}_{[n]}\,z^{-n-1}$,
and the fact that according to the Gaussian decomposition 
\eqref{eq:GC3} we have $t^{\ell,\ell+1}_{[0]}=\fF^{\ell+1,\ell}_{[0]}$ and 
$t^{\ell+1,\ell}_{[0]}=\eE^{\ell,\ell+1}_{[0]}$. Using these relations one can calculate 
the action of screening operators $\cS^E_\ell$ and $\cS^F_\ell$ on arbitrary 
monodromy entry $t^{i,j}(z)$. Indeed it follows from \eqref{eq:rtt3}
 that 
\begin{equation}\label{eq:Sc-F}
\begin{split}
\cS^F_\ell\Big(t^{i,j}(z)\Big)&=\delta^{\ell,j}\,t^{i,\ell+1}(z)-\delta^{i,\ell+1}\,t^{\ell,j}(z)+
2\Big(\delta^{\ell,i'}\,t^{(\ell+1)',j}(z)-\delta^{\ell+1,j'}\,t^{i,\ell'}(z)\Big)\,+\\
&\quad +\sum_{a=3'}^3\Big(F^{\ell\, i;\ell+1\,a}\,t^{a,j}(z)-F^{\ell+1\, j;\ell\,a}\,t^{i,a}(z)\Big)\,.
\end{split}
\end{equation} 
The action of screening operators $\cS^E_\ell$ on $t^{i,j}(z)$ are given by the same formulas
\eqref{eq:Sc-F} where one should exchange indices $\ell\leftrightarrow \ell+1$ in the r.h.s.

For example, one can easily calculate from \eqref{eq:Sc-F} for $(\ell,i,j)=(1,2,3)$, $(1,1,3)$
and $\cS^F_1\big(k^3(z)\big)=0$ that 
\begin{equation}\label{eq:SR31}
\cS^F_1\Big(\fF^{3,2}(z)\Big)=-\,3\,\fF^{3,1}(z),\qquad \cS^F_1\Big(\fF^{3,1}(z)\Big)=0\,.
\end{equation}
The first relation expresses the Gaussian coordinate $\fF^{3,1}(z)$ in terms of the generating 
coordinates. Combinations of these 
relations proves the Serre relations \eqref{eq:FFS1}. 
We  end the proof of this theorem in the appendix~\ref{app:AppD}. 
\end{proof}

\begin{prop}\label{pr:nor-ord}
The following relations between Gaussian coordinates $k^j(z)$, 
$\fF^{i+1,i}(w)$, $\eE^{i,i+1}(w)$, $j=1,2,3$, $i=1,2$ in the Yangian $Y(\fg_2)$ are valid.
\begin{enumerate} 
\item The diagonal Gaussian coordinates 
$k^j(z)$, $j=1,2,3$ commute 
and the following combination of the diagonal Gaussian coordinates 
\begin{equation}\label{eq:cen-z}
\fzz(z)=\frac{k^1(z)\,k^1(z-2\,c)\,k^2(z-3\,c)\,k^2(z-5\,c)\,k^3(z-6\,c)\,}
{k^3(z-2\,c)\,k^3(z-3\,c)\,k^3(z-5\,c)}
\end{equation}
is central in $\YR(\fg_2)$.
\item The relations of the diagonal Gaussian coordinates $k^j(z)$, $j=1,2,3$
with the simple-root Gaussian coordinates 
$\fF^{i+1,i}(w)$,  $i=1,2$  are given by
\begin{subequations}\label{eq:kFF}
\begin{equation}\label{eq:kFF1}
k^3(z)\, \fF^{2,1}(w)\, k^3(z)^{-1}=\fF^{2,1}(w)\,,
\end{equation}
\begin{equation}\label{eq:kFF2}
k^3(z)\, \fF^{3,2}(w)\, k^3(z)^{-1}=f(z,w)\,\fF^{3,2}(w)-g(z,w)\,\fF^{3,2}(z)\,,
\end{equation}
\begin{equation}\label{eq:kFF3}
k^2(z)\, \fF^{2,1}(w)\, k^2(z)^{-1}=f_3(z,w)\,\fF^{2,1}(w)-3\,g(z,w)\,\fF^{2,1}(z)\,,
\end{equation}
\begin{equation}\label{eq:kFF4}
k^2(z)\, \fF^{3,2}(w)\, k^2(z)^{-1}=f(w,z)\,\fF^{3,2}(w)-g(w,z)\,\fF^{3,2}(z)\,,
\end{equation}
\begin{equation}\label{eq:kFF5}
k^1(z)\, \fF^{2,1}(w)\, k^1(z)^{-1}=f_3(w,z)\,\fF^{2,1}(w)-3\,g(w,z)\,\fF^{2,1}(z)\,,
\end{equation}
\begin{equation}\label{eq:kFF6}
k^1(z)\, \fF^{3,2}(w)\, k^1(z)^{-1}
=\frac{h(w,z)}{h_3(w,z)}\,\fF^{3,2}(w)+\frac{2\,\fF^{3,2}(z-3\,c)}{h_3(w,z)}\,.
\end{equation}
\end{subequations}
The relations between the diagonal Gaussian coordinates 
$k^j(z)$, $j=1,2,3$ and the simple-root Gaussian coordinates 
$\eE^{i,i+1}(w)$,  $i=1,2$  can be obtained  from 
\eqref{eq:kFF} through a formal replacement
\begin{equation}\label{eq:ant-mor}
\fF^{i+1,i}(z)\ \mapsto\ \eE^{i,i+1}(z)\,,\qquad k_j(z)\ \mapsto\ k_j(z)^{-1}\,.
\end{equation}
The r.h.s. of the relations \eqref{eq:kFF2}--\eqref{eq:kFF5} 
are regular when $w\to z$.
The r.h.s. of the relation \eqref{eq:kFF6} is regular when $w\to z-3\,c$.  
\item 
Let $\nusp_i=1+2\delta^{i,1}$.
For $i,j=1,2$ the following  relations between the simple root Gaussian coordinates 
$\eE^{i,i+1}(w)$ and $\fF^{j+1,j}(z)$,  $i,j=1,2$ are valid 
\begin{equation}\label{eq:EF}
   \left[ \eE^{i,i+1}(z), \fF^{j+1,j}(w) \right] = 
   \delta_{i,j}\,\nusp_i\,g(z,w) \left( \frac{k^i(w)}{k^{i+1}(w)} - 
   \frac{k^i(z)}{k^{i+1}(z)}\right)\,.
\end{equation}
\end{enumerate}
\end{prop}
\begin{proof}
We shift the  proof of  this proposition to the appendix~\ref{app:AppC}. 
\end{proof}

\begin{prop}\label{pr:Ser-rel}
For $i\in\{1,2\}$ the following relations between the Gaussian coordinates 
$\fF^{i+1,i}(z)$ and between the Gaussian coordinates  $\eE^{i,i+1}(z)$ are valid. 
\begin{subequations}\label{eq:SR-type}
\begin{equation}\label{eq:FF1}
\begin{split}
h_{\nusp_i}(z,w)\,\fF^{i+1,i}(z)\,\fF^{i+1,i}(w)&+
h_{\nusp_i}(w,z)\,\fF^{i+1,i}(w)\,\fF^{i+1,i}(z)=\nusp_i\,\Big(\fF^{i+1,i}(z)^2+\fF^{i+1,i}(w)^2\Big)\,,
\end{split}
\end{equation}
\begin{equation}\label{eq:EE1}
\begin{split}
h_{\nusp_i}(z,w)\,\eE^{i,i+1}(w)\,\eE^{i,i+1}(z)&+
h_{\nusp_i}(w,z)\,\eE^{i,i+1}(z)\,\eE^{i,i+1}(w)
=\nusp_i\,\Big(\eE^{i,i+1}(z)^2+\eE^{i,i+1}(w)^2\Big)\,,
\end{split}
\end{equation}
\begin{equation}\label{eq:FF12}
h_3(w,z)\,\fF^{2,1}(z)\,\fF^{3,2}(w)=
g(w,z)^{-1}\,\fF^{3,2}(w)\,\fF^{2,1}(z)
-\Big(\Big[\fF^{2,1}_{[0]},\fF^{3,2}(w)\Big]+ \Big[\fF^{3,2}_{[0]},\fF^{2,1}(z)\Big]\Big)\,,
\end{equation}
\begin{equation}\label{eq:EE12}
g(w,z)^{-1}\,\eE^{1,2}(z)\,\eE^{2,3}(w)=
h_3(w,z)\,\eE^{2,3}(w)\,\eE^{1,2}(z)
-\Big(\Big[\eE^{1,2}_{[0]},\eE^{2,3}(w)\Big]+
\Big[\eE^{2,3}_{[0]},\eE^{1,2}(z)\Big]\Big)\,,
\end{equation}
\begin{equation}\label{eq:FFS1}
\mathop{\rm Sym}\limits_{z_1,z_2}
\Big[\fF^{2,1}(z_1),\Big[\fF^{2,1}(z_2),\fF^{3,2}(w)\Big]\Big]=0\,,
\end{equation}
\begin{equation}\label{eq:FFS2}
\mathop{\rm Sym}\limits_{w_1,w_2,w_3,w_4}
\Big[\fF^{3,2}(w_1),\Big[\fF^{3,2}(w_2),\Big[\fF^{3,2}(w_3),\Big[\fF^{3,2}(w_4),\fF^{2,1}(z)
\Big]\Big]\Big]\Big]=0\,.
\end{equation}
\end{subequations}
\end{prop}
\begin{proof}
The equations \eqref{eq:FFS1} and \eqref{eq:FFS2} are called Serre relations. 
They are the same Serre relations for the simple root Gaussian coordinates $\eE^{i,i+1}(z)$
after the replacements \eqref{eq:ant-mor} in \eqref{eq:FFS1} and \eqref{eq:FFS2}.
We shift the  proof of  this proposition to the appendix~\ref{app:AppD}. 
\end{proof}

\begin{prop}\label{pr:GC-rel}
The relations  \eqref{eq:C=1} and the normal ordering relations of the proposition~\ref{pr:nor-ord}
imply the following constraints for the simple root generating series 
$\eE^{i,i+1}(z)$, $\fF^{i+1,i}(z)$, $k^i(z)$ for $i=3',2',1',0$
\begin{subequations}\label{eq:EF-rel}
\begin{equation}\label{eq:EF-rel2}
 \eE^{3',2'}(z) = -\  \eE^{2,3}(z - 5\,c),\quad 
  \fF^{2',3'}(z) = -\  \fF^{3,2}(z - 5\,c)\,,
\end{equation}
\begin{equation}\label{eq:EF-rel3}
 \eE^{2',1'}(z) = -\  \eE^{1,2}(z - 2\,c),\quad 
  \fF^{1',2'}(z) = -\  \fF^{2,1}(z - 2\,c)\,,
\end{equation}
\begin{equation}\label{eq:EF-rel4}
 \eE^{1',0}(z) = \sqrt{2}\, \eE^{2,3}(z - 2\,c),\quad 
  \fF^{0,1'}(z) = \sqrt{2}\, \fF^{3,2}(z - 2\,c)\,,
\end{equation}
\begin{equation}\label{eq:EF-rel1}
 \eE^{0,1}(z) = -\ \sqrt{2}\, \eE^{2,3}(z - 3\,c),\quad 
  \fF^{1,0}(z) = -\ \sqrt{2}\, \fF^{3,2}(z - 3\,c)\,,
\end{equation}
\end{subequations}
\begin{equation}\label{eq:kk-rel}
\frac{k^{3'}(z)}{k^{2'}(z)}=\frac{k^2(z-5c)}{k^3(z-5c)},\quad
\frac{k^{2'}(z)}{k^{1'}(z)}=\frac{k^1(z-2c)}{k^2(z-2c)},\quad
\frac{k^{1'}(z)}{k^0(z)}=\frac{k^2(z-2c)}{k^3(z-2c)},\quad
\frac{k^0(z)}{k^1(z)}=\frac{k^2(z-3c)}{k^3(z-3c)}\,.
\end{equation}
The normalisation, in the Yangian $\YR(\fg_2)$, of the central element $W(z)$ is given by $W(z)=\mathbf{1}$. 
\end{prop}
\begin{proof}
We prove this proposition following the ideas of the paper \cite{LPRS18}
by considering the relation \eqref{eq:GC10} and 
the commutation relations \eqref{eq:rtt3} in terms of the Gaussian coordinates 
\eqref{eq:GC3}, \eqref{eq:GC4}  and \eqref{eq:GC8}, \eqref{eq:GC9}.

\begin{itemize}

\item
For $i=j=3$ the relation \eqref{eq:GC10} proves   that 
\begin{equation}\label{eq:kk-rel1}
k^{3'}(z)=k^3(z-6\,c)^{-1}\,.
\end{equation}

\item From \eqref{eq:kFF2} and a similar relation for the Gaussian coordinates 
$k^3(z)$, $\eE^{2,3}(w)$ one gets 
\begin{equation}\label{eq:kEF-sp}
k^3(z)^{-1}\,\fF^{3,2}(z)\,k^3(z)=\fF^{3,2}(z+c),\qquad 
k^3(z)\,\eE^{2,3}(z)\,k^3(z)^{-1}=\eE^{2,3}(z+c)\,.
\end{equation} 
Considering the symmetry relation \eqref{eq:GC10} for 
$i=j-1=3$ and $i-1=j=3$ and using \eqref{eq:kEF-sp} we get the relation 
\eqref{eq:EF-rel2}. 

\item For $i=j=2$ the relation \eqref{eq:GC10} and the equalities \eqref{eq:kEF-sp}
prove first constraint in \eqref{eq:kk-rel}. 

\item In order to prove the relations \eqref{eq:EF-rel3} one has to consider the symmetry 
relations \eqref{eq:GC10} for 
$i=j-1=2$, $i-1=j=2$ and $i=j-2=3$, $i-2=j=3$ and written in terms of the Gaussian coordinates. 
For example, in order to prove the relation $\fF^{1',2'}(z)=-\fF^{2,1}(z-2\,c)$ one has 
to substitute the Gaussian version of the symmetry relation $t^{1,3}(z-6\,c)=\hat t^{1,3}(z)$ into 
relation $t^{1,2}(z-6\,c)=\hat t^{1,2}(z)$ and use the equality 
\ref{eq:EF-Fk} at $w\to z-5\,c$ and $z\to z-6\,c$. The desired relation follows 
from \eqref{eq:kFF1} and the relation  
\begin{equation*}
k^2(z)^{-1}\,\fF^{2,1}(z)\, k^2(z)=\fF^{2,1}(z+3\,c)\,.
\end{equation*} 
The latter relation is a consequence of \eqref{eq:kFF3}. 

\item To prove second constraint in \eqref{eq:kk-rel} one has to start from the symmetry relation 
for $i=j=1$ and perform similar calculations as in the previous items. 

\item Finally, to prove \eqref{eq:EF-rel4} and third constraint in \eqref{eq:kk-rel} one has 
to use the symmetry relation  \eqref{eq:GC10} for 
$i=j-1=1$, $i-1=j=1$ and $i=j=0$ using the relations obtained in the 
previous steps as well as relation \eqref{eq:EF-rel1} already proved in 
proposition~\ref{pr:nor-ord}. 

\item 
Finally, from the $RTT$ relation $\Rel{01;10}$ and the 
relation \eqref{eq:EF-rel1} proved in proposition~\ref{pr:nor-ord}, one gets the last constraint in \eqref{eq:kk-rel}. 

The constraints for the diagonal Gaussian coordinates \eqref{eq:kk-rel} 
allow to fix the value of the central element $W(z)$. Indeed,  
$\fzz(z)$ being central in the Yangian (which is centerless), we get that
$\fzz(z)=\fzc(z)\,\mathbf{1}$, where $\fzc(z)$ is a series in $z^{-1}$
which starts from 1.  
On the other hand  we observe that combining the formulas \eqref{eq:kk-rel} 
one gets 
\begin{equation*}
k^{3'}(z)=\fzc(z)\,k^3(z-6\,c)^{-1}\,.
\end{equation*}
Then the  relation \eqref{eq:kk-rel1}  proves that $\fzc(z)=1$ and 
the equality \eqref{eq:cen-z} becomes
\begin{equation}\label{eq:sp-k}
k^1(z)\,k^1(z-2\,c)=\frac{k^3(z-2\,c)\,k^3(z-3\,c)\,k^3(z-5\,c)}
{k^2(z-3\,c)\,k^2(z-5\,c)\,k^3(z-6\,c)}\,.
\end{equation} 
This relation allows to find recursively the modes 
$k^1_{[n]}$ in terms of the generating ones 
$k^2_{[n]}$ and $k^3_{[n]}$.
\end{itemize}
\end{proof}

\section*{Acknowledgements}
S.~P. and E.~R. acknowledge financial support from the ANR AAPG-2026 grant SIMBA, number ANR-26-CE57-1985.
The work of A.~L. was supported by the Beijing Natural Science Foundation (IS24006) and Beijing
Talent Program.

\appendix

\section{Explicit expression and properties of the $\beta$-vector}
\label{app:beta}

We remind that $\beta^{ijk}$ is totally anti-symmetric, i.e. $\beta^{ijk}=-\beta^{ikj}=-\beta^{jik}$ and $\beta^{ijk}=0$ if $i=j$ or $j=k$ or $i=k$.
The fully anti-symmetric tensor $\beta^{ijk}$ is defined up to some gauge transformations. 
In this paper we use the gauge such that 
 the non-zero entries of $\beta$ are given by (up to permutations of the indices)
\begin{equation}\label{eq:beta1}
\beta^{3'03}=1\,,\quad \beta^{2'02}=  - 1\,, \quad
\beta^{1'01}=  - 1\,, \quad 
\beta^{3'12}= \sqrt{2}\,,\quad  \beta^{2'1'3}= \sqrt{2 }\,.
\end{equation}
Note that 
\begin{equation}\label{eq:beta33}
 \beta^{ijk} = 0\,, \quad \text{if}\quad i + j + k \ne 0.
\end{equation}

Let $\is$ be ordered set of indices $\{3',1,2\}$ and $\is'$ be ordered set  of indices 
$\{2',1',3\}$. Then $\beta^{ijk}$ 
is invariant under a simultaneous cyclic shift of the indices in the set \(\is\) and an opposite shift in \(\is'\). Property \eqref{eq:beta33} implies 
the property  \eqref{eq:F-prop} 
of 
$F^{ik;j\ell}$.
Denote by $\varepsilon_{\is}^{ikm}$ a fully antisymmetric 
Levi-Civita symbol of the set of the 
indices $\is$  normalized in such a way that $\varepsilon_{\is}^{3'12}=1$.
We set $\varepsilon_{\is}^{ikm}$ equal to zero if any pair of its indices belongs 
to different sets $\is$ and $\is'$.
The Levi-Civita symbol $\varepsilon_{\is'}^{ikm}$ of the set of the indices $\is'$ 
is the same fully antisymmetric tensor 
normalized as $\varepsilon_{\is'}^{2'1'3}=1$ and with the same vanishing property 
if any pair of the indices $i,k,m$ belongs to the different sets $\is$ and $\is'$.
Then the tensor $\beta^{ikm}$ can be presented in the form
\begin{equation}\label{eq:beta2}
\beta^{ikm}=\begin{cases}
\displaystyle  \delta^{i,k'}\,\sum_{a\in\is}\Big(\delta^{i,a'}-\delta^{i,a}\Big),
&m=0,\quad i,k\not=0\,,\\[4mm]
\sqrt2\,\varepsilon_{\is}^{ikm}+\delta^{i,0}\,\delta^{k,m'}-\delta^{i,m'}\,\delta^{k,0},&m\in\is\,,
\\[2mm]
\sqrt2\,\varepsilon_{\is'}^{ikm}-\delta^{i,0}\,\delta^{k,m'}+\delta^{i,m'}\,\delta^{k,0},&m\in\is'\,.
\end{cases}
\end{equation}

The vector $\beta$ can be viewed as the 3-form
\begin{equation}\label{eq:beta3}
\beta=e^{3'}\wedge e^0\wedge e^3 -e^{2'}\wedge e^0\wedge e^2 -
e^{1'}\wedge e^0\wedge e^1 + \sqrt2\, e^{3'}\wedge e^1\wedge e^2+
\sqrt2\,e^{2'}\wedge e^{1'}\wedge e^{3}\,.
\end{equation}

\begin{rmk}
For completeness, we give the 3-form used in \cite{MRR16}
\begin{equation*}
\beta_{MRR}=\sqrt2\,e^{3'}\wedge e^{2'}\wedge e^{1'} + e^{3'}\wedge e^{0}\wedge e^3 +
e^{2'}\wedge e^0\wedge e^2 + e^{1'}\wedge e^0\wedge e^1 + 
\sqrt2\, e_1\wedge e_2\wedge e_3\,.
\end{equation*}
It corresponds to a rotation of $-\beta$ by $M=\bI-e^{3',3'}-e^{3,3}-e^{3',3}-e^{3,3'}$ which exchanges the indices $3'$ and 3:
\begin{equation*}
\beta_{MRR} = -M_1\,M_2\,M_3\,\beta.
\end{equation*}
Non-zero values of the tensor components $\beta_{MRR}^{ikm}$ 
(up to permutations of the indices) are 
\begin{equation*}
\beta_{MRR}^{3'2'1'}=\sqrt{2}\,,\quad   \beta_{MRR}^{3'03}=  1\,,\quad 
\beta_{MRR}^{2'02}=  1\,,\quad 
\beta_{MRR}^{1'01}=  1\,,\quad 
\beta_{MRR}^{123}=   \sqrt{2}\,.
\end{equation*}
\end{rmk}

The explicit presentation \eqref{eq:beta2}  of the tensor $\beta^{ikm}$ 
allows to find the explicit presentation \eqref{eq:F-ten} of the tensor $F^{ik;j\ell}$ 
which is needed to work with the commutation relations \eqref{eq:rtt3}.
Recall that 
\begin{equation}\label{eq:beta4}
F^{ik;j\ell}=-F^{ki;j\ell}=-F^{ik;\ell j}=F^{ki;\ell j}=F^{j\ell;ik}=\sum_{m=3'}^3\beta^{ikm}\,
\beta^{jlm}\,,
\end{equation}
 where tensors $\beta^{ikm}$ and $\beta^{j\ell m}$ are given by the formulas \eqref{eq:beta2}.
According to definition of  the tensor 
$F^{ik;j\ell}$ and \eqref{eq:beta33} it  satisfies following properties 
\begin{equation}\label{eq:F-prop}
F^{ik;j\ell}=0\quad\mbox{if}\quad i+k\not=j+\ell\,.
\end{equation}
For ${\rm sgn}(i)={\rm sgn}(k)$ we also have
$F^{ik;j\ell}=0$ if $i\in\is,\  k\in\is'$
or $i\in\is',\  k\in\is$.


\section{Proof of the proposition~\ref{pr:nor-ord}}\label{app:AppC}

The propositions~\ref{pr:nor-ord} and \ref{pr:GC-rel} allow for a normal ordered form for
  any element of the Yangian $\YR(\fg_2)$  written in terms of Gaussian coordinates. The order
is such that $\fF^{j,i}(z)$ precede $k^j(u)$, and the latter precede $\eE^{i,j}(w)$. 
Indeed, relations of the proposition~\ref{pr:GC-rel} 
allows to express any Gaussian coordinate in terms of the generating ones given by 
theorem~\ref{thm:main}. 
Then, the relations \eqref{eq:kFF1}--\eqref{eq:kFF6},
\eqref{eq:EF} and the relations between $k^j(z)$ and $\eE^{i,j}(w)$ obtained from the former ones
by the replacement \eqref{eq:ant-mor} serve as rules to normal order
of any non-ordered product of the generating Gaussian coordinates. 

Calculations in each item listed below correspond to the  terms $\cR^{i,j;k,\ell}$ coming from the
relation \eqref{eq:rtt3} of  fixed degree $\dep=i+j+k+\ell$, 
$4\leq \dep\leq 12$. For a given degree $\dep$, we group the relations according to the value of $|\dem|=|i-j+k-\ell|$.
At each step of these calculations we  
 use the results of the normal ordering of the Gaussian coordinates obtained 
in the previous steps. We  use notations $\eE^{i,j}(\cdot)$, $\fF^{j,i}(\cdot)$,
$k^j(\cdot)$ to stress that these Gaussian coordinates depends on the formal 
parameters either  $z$ or $w$.

\begin{itemize}

\item $\dep=12$. There is only one relation  $\Rel{33;33}$ of degree $\dem=0$
which is equivalent to the commutativity of diagonal Gaussian coordinate 
$[k^3(z),k^3(w)]=0$ since according to Gaussian decomposition \eqref{eq:GC4}
$t^{3,3}(z)=k^3(z)$.  

\item $\dep=11$. There are two relations of degrees $\dem=\pm1$. 
The relation for $\dem=-1$  is  
\begin{equation*}
t^{3,3}(z)\,t^{2,3}(w)=f(z,w)\,t^{2,3}(w)\,t^{3,3}(z)-g(z,w)\,t^{2,3}(z)\,t^{3,3}(w)
\end{equation*}
and after multiplying it from the right by $k^3(w)^{-1}$ 
one gets 
\begin{equation}\label{eq:3323b}
k^3(z)\, \fF^{3,2}(w)=\Big(f(z,w)\,\fF^{3,2}(w)-g(z,w)\,\fF^{3,2}(z)\Big)\,k^3(z)\,,
\end{equation}
which is equivalent to  \eqref{eq:kFF2} since $k^3(z)$ is invertible 
as a formal series in $z^{-1}$. The other case $\dem=1$ yields the relation obtained from 
  \eqref{eq:kFF2} after the replacement \eqref{eq:ant-mor}.
Relation \eqref{eq:3323b} is viewed as a normal ordering rule between $k^3(z)$ and $\fF^{3,2}(w)$. 
 
\item $\dep=10$. There are two relations of degree $\dem=0$, $\Rel{22;33}$ and $\Rel{23;32}$.  
Substituting the Gaussian decomposition \eqref{eq:GC4} for $j=2,3$ into $\Rel{22;33}$ and 
using the normal ordering rules obtained in the previous item 
 we prove commutativity $[k^2(z),k^3(w)]=0$. 
 Isolating the commutator $[\eE^{2,3}(w),\fF^{3,2}(z)]$ in the 
relation $\Rel{23;32}$ and ordering all other terms using
the previous results proves   the relation  \eqref{eq:EF} for $i=j=2$. 

Still for $\dep=10$, there are two relations with $\dem=\pm2$: $\Rel{33;31}$ and $\Rel{33;13}$.
These relations
lead to an  ordering rule between $k^3(z)$ and $\fF^{3,1}(w)$, or $\eE^{1,3}(w)$, similar to
relation \eqref{eq:3323b}:
\begin{equation*}
k^3(z)\, \fF^{3,1}(w)=\Big(f(z,w)\,\fF^{3,1}(w)-g(z,w)\,\fF^{3,1}(z)\Big)\,k^3(z)\,.
\end{equation*}

\item $\dep=9$.  
In this case there are several  relations of degrees $\dem=\pm1$.   
The relations $\Rel{12;33}$ and $\Rel{22;23}$
yield equalities \eqref{eq:kFF1} and \eqref{eq:kFF4} after a normal ordering procedure. 
Analogously, the relations associated with 
the commutators $\Rel{21;33}$ and $\Rel{22;32}$
allow to get  similar normal ordering rules for the non-ordered products   
$\eE^{1,2}(z)\,k^3(w)$ and $\eE^{2,3}(w)\,k^2(z)$. 
Considering now $\Rel{32;13}$  one gets,
using \eqref{eq:kFF1} and the previous results, the normal ordering rule 
\begin{equation}\label{eq:EF-Fk}
 \left[ \eE^{2,3}(w), \fF^{3,1}(z) \right] = 
   g(z,w)\, \left(  \fF^{2,1}(w) \, k^2(w)\,k^{3}(w)^{-1}
   -  \fF^{2,1}(z)  \,  k^2(z)\,k^{3}(z)^{-1}  \right)\,.
\end{equation}
The relation $\Rel{31;23}$ provides a similar 
relation between the Gaussian coordinates $\eE^{1,3}(z)$, $\fF^{3,2}(w)$.

\item $\dep=8$. Performing the normal ordering of the Gaussian coordinates in the relations 
$\Rel{11;33}$ and $\Rel{22;22}$
one proves the commutators $[k^1(z),k^3(w)]=0$, $[k^2(z),k^2(w)]=0$. 
Relations $\Rel{12;32}$ and $\Rel{21;23}$
imply   the 
relations \eqref{eq:EF} for $i=2$, $j=1$ and $i=1$, $j=2$ respectively. 
The relation  $\Rel{31;13}$  allows to get a normal order rule 
for the composed Gaussian coordinates $\eE^{1,3}(z)$ and $\fF^{3,1}(w)$.
These composed Gaussian coordinates 
can be expressed through generating Gaussian coordinates considering 
the coefficients at $z^{-1}$ or $w^{-1}$ in the relations 
$\Rel{12;23}$ and $\Rel{21;32}$ (see, for example, 
equality \eqref{eq:ZM-F2a} in 
appendix~\ref{app:AppD}).

\item $\dep=7$. 
So far in all calculations of the previous items only the first line in \eqref{eq:rtt3} 
played a the role since the second and third lines vanish. Starting from 
the degree $\dep=7$ the second line in \eqref{eq:rtt3}  is still vanishing but 
both first and third lines should be taken into account. 

We consider first the relations $\Rel{22;21}$ and $\Rel{22;12}$ of
degrees $\dem=\pm1$. 
We start from the relation of degree $\dem=-1$ which takes the form 
\begin{equation}\label{eq:2212}
\begin{split}
t^{2,2}(z)\,t^{1,2}(w)&=f(z,w)\,t^{1,2}(w)\,t^{2,2}(z)-g(z,w)\,t^{1,2}(z)\,t^{2,2}(w)\,+\\
&\quad +h_4(z,w)^{-1}\,\sum_{a,b}F^{21;ab}\,t^{a,2}(z)\,t^{b,2}(w)\,,
\end{split}
\end{equation}
According to \eqref{eq:beta4} we have
\begin{equation}\label{eq:F21ab}
F^{21;ab}=-\sqrt2\,\beta^{ab3'}
=\sqrt2\Big(\delta^{a,3}\,\delta^{b,0}-\delta^{a,0}\,\delta^{b,3}\Big)+
2\Big(\delta^{a,2}\,\delta^{b,1}-\delta^{a,1}\,\delta^{b,2}\Big)
\end{equation}
and equality \eqref{eq:2212} becomes 
\begin{equation}\label{eq:2212a}
\begin{split}
t^{2,2}(z)\,t^{1,2}(w)&=f(z,w)\,t^{1,2}(w)\,t^{2,2}(z)-g(z,w)\,t^{1,2}(z)\,t^{2,2}(w)\,+\\
&\quad +h_4(z,w)^{-1}\,\Big(
\sqrt2(t^{3,2}(z)\,t^{0,2}(w)-t^{0,2}(z)\,t^{3,2}(w))+\\
&\qquad+
2(t^{2,2}(z)\,t^{1,2}(w)-t^{1,2}(z)\,t^{2,2}(w))\Big).
\end{split}
\end{equation}

In the latter relation  the  product $t^{3,2}(z)\,t^{0,2}(w)$
should be normal ordered. To normal order this product 
we consider the  relation $\Rel{32;02}$ to get 
\begin{equation}\label{eq:3202}
\begin{split}
&\sqrt2\,h_4(z,w)^{-1}\Big(t^{3,2}(z)\,t^{0,2}(w)-t^{0,2}(z)\,t^{3,2}(w)\Big)=\\
&\quad =
2\,h_3(z,w)^{-1}\,h_4(z,w)^{-1}\Big(t^{2,2}(z)\,t^{1,2}(w)-t^{1,2}(z)\,t^{2,2}(w)\Big)+\\
&\qquad+\sqrt2\, h_3(z,w)^{-1}
\,f(z,w)\Big(t^{0,2}(w)\,t^{3,2}(z)-t^{0,2}(z)\,t^{3,2}(w)\Big).
\end{split}
\end{equation}
 Substituting \eqref{eq:3202} in the r.h.s. of \eqref{eq:2212a} one gets
\begin{equation}\label{eq:t2212}
\begin{split}
t^{2,2}(z)\,t^{1,2}(w) &=f_3(z,w)\,t^{1,2}(w)\,t^{2,2}(z) -
3\,g(z,w)\,t^{1,2}(z)\,t^{2,2}(w)\\
&+\sqrt2\,g(z,w)\, \Big(t^{0,2}(w)\,t^{3,2}(z) -t^{0,2}(z)\,t^{3,2}(w)\Big).
\end{split}
\end{equation}
Using the normal ordering rules obtained in the previous items   one gets from \eqref{eq:t2212}
\begin{equation*}
k^2(z)\,\fF^{2,1}(w)=\Big(f_3(z,w)\,\fF^{2,1}(w)-3\,g(z,w)\,\fF^{2,1}(z)\Big)\,k^2(z)
\end{equation*}
which is equivalent to \eqref{eq:kFF3}. 
The relation which follows from  $\Rel{22;21}$ 
can be treated analogously to get a normal order rule between $k^2(z)$ and $\eE^{1,2}(z)$.

Consider now the relation $\Rel{23;11}$
of the same degree $\dep=7$. Performing similar calculations as above 
one gets  first
\begin{equation}\label{eq:1123}
k^1(w)\,\fF^{3,2}(z)\,k^3(z)=
\frac{h_2(z,w)}{h_4(z,w)}\,\fF^{3,2}(z)\,k^3(z)\,k^1(w)-\frac{\sqrt2}{h_4(z,w)}\,
k^3(z)\,\fF^{1,0}(w)\,k^1(w)\,.
\end{equation}
To normal order the second term in the r.h.s. of this equality 
we consider the relation $\Rel{33;01}$. After the normal ordering procedure 
this relation yields
\begin{equation}\label{eq:3310}
k^3(z)\,\fF^{1,0}(w)=\left(
\frac{h_4(z,w)}{h_3(z,w)}\,\fF^{1,0}(w)+\frac{\sqrt2}{h_3(z,w)}\,\fF^{3,2}(z)\right)k^3(z)\,.
\end{equation}
Substituting \eqref{eq:3310} to \eqref{eq:1123} and using the identity 
\begin{equation}\label{eq:ident}
h_3(z,w)\,h_2(z,w)-2=h_4(z,w)\,h(z,w)
\end{equation}
one gets 
\begin{equation}\label{eq:1132a}
k^1(w)\,\fF^{3,2}(z)=
\left(\frac{h_1(z,w)}{h_3(z,w)}\,\fF^{3,2}(z)-\frac{\sqrt2}{h_3(z,w)}\,\fF^{1,0}(w)\right)
\,k^1(w)\,.
\end{equation}

Let us  sum up  
equality \eqref{eq:3323b} multiplied by $\sqrt2$ and 
equality \eqref{eq:3310} taken at shifted values of $w\to w+3\,c$. One gets 
\begin{equation*}
k^3(z)\,\Big(\sqrt2\,\fF^{3,2}(w)+\fF^{1,0}(w+3\,c)\Big)=
f(z,w)\,\Big(\sqrt2\,\fF^{3,2}(w)+\fF^{1,0}(w+3\,c)\Big)\,k^3(z)\,.
\end{equation*}
Evaluating the latter equality at $z=w-c$ and 
multiplying resulting relation from the left by $k^3(w-c)^{-1}$ 
we find the relation \begin{equation}\label{eq:1032r} 
\fF^{1,0}(w+3\,c)+\sqrt2\,\fF^{3,2}(w)=0\,.
\end{equation}
This proves that \eqref{eq:1132a} is equivalent to \eqref{eq:kFF6} 
and yields also one of the relations in \eqref{eq:EF-rel1} of the proposition~\ref{pr:GC-rel}.

Analogously,  considering relations $\Rel{32;11}$ and $\Rel{33;10}$
one finds the relation $\eE^{0,1}(z)=-\sqrt2\,\eE^{2,3}(z-3\,c)$ and prove an
analog of  \eqref{eq:kFF6} for the conjugation $k^1(z)^{-1}\,\eE^{2,3}(w)\,k^1(z)$. 

\item $\dep=6$. 
In this case we consider the relation $\Rel{21;12}$ of degree $\dem=0$. 
Using the expression \eqref{eq:F21ab} for the tensor components 
$F^{21;ab}$ this relation  can be explicitly written as follows
\begin{equation}\label{eq:2112}
\begin{split}
&\frac{h_2(z,w)}{h_4(z,w)}\,\big[t^{2,1}(z),t^{1,2}(w)\big]=\left(g(z,w)+\frac{2}{h_4(z,w)}\right)
\Big(t^{1,1}(w)\,t^{2,2}(z)-t^{1,1}(z)\,t^{2,2}(w)\Big)\,+\\
&\qquad+\sqrt2\,h_4(z,w)^{-1}\Big(t^{3,1}(z)\,t^{0,2}(w)-
t^{0,1}(z)\,t^{3,2}(w)+t^{1,0}(w)\,t^{2,3}(z)-t^{1,3}(w)\,t^{2,0}(z)\Big)\,.
\end{split}
\end{equation}
To proceed further we need to normal order the terms 
$t^{3,1}(z)\,t^{0,2}(w)$ and $t^{1,0}(w)\,t^{2,3}(z)$ in the r.h.s. of this equality. 
To do this we explore the relations $\Rel{31;02}$, $\Rel{23;10}$, and $\Rel{33;00}$.
Isolating in the relation \eqref{eq:2112} the commutator 
$[\eE^{1,2}(w),\fF^{2,1}(z)]$ and normal ordering the other terms of  \eqref{eq:2112} we 
prove the relation \eqref{eq:EF} for $i=j=1$ using besides 
 \eqref{eq:ident} another identity for the rational functions 
\begin{equation*}
g(z,w)+\frac{2}{h_4(z,w)}+\frac{2}{h_4(z,w)\,h_3(z,w)}=3\,g(z,w)\,\frac{h(z,w)}{h_3(z,w)}\,.
\end{equation*}
To prove the commutativity of $[k_1(z), k_2(w)] = 0$ one has to start from the 
relation $\Rel{11;22}$ and uses the normal ordering rules obtained in the previous items.

\item $\dep=5$. For this degree we consider relations
$\Rel{21;11}$ and $\Rel{12;11}$ of 
degrees $\dem=\pm1$.  Again we start from degree $\dem=-1$ relation. 
To lighten the presentation we will write equalities modulo 
normal ordered 'unwanted' terms 
which have Gaussian coordinates $\eE^{i,j}(\cdot)$, $0\leq i<j\leq 3$ on the right. 
Relation $\Rel{12;11}$ takes the form 
\begin{equation*}
\begin{split}
\frac{h_2(z,w)}{h_4(z,w)}\,t^{1,1}(w)\,t^{1,2}(z)&\sim f(z,w)\,t^{1,2}(z)\,t^{1,1}(w)
-(g(z,w)+2\,h_4(z,w)^{-1})\,t^{1,2}(w)\,t^{1,1}(z)\,+\\
&\qquad +\sqrt2\,h_4(z,w)^{-1}\,t^{1,0}(w)\,t^{1,3}(z)\,.
\end{split}
\end{equation*}

In order to normal order the last term in this equality we use 
relation $\Rel{13;10}$ which modulo the same unwanted terms  takes the form 
\begin{equation*}
\sqrt2\,t^{1,0}(w)t^{1,3}(z)
\sim\frac{2}{h_3(z,w)}
\Big(t^{1,1}(w)t^{1,2}(z) -t^{1,2}(w)t^{1,1}(z)\Big).
\end{equation*}

Substituting this expression to the previous one and using identity \eqref{eq:ident}
we get 
\begin{equation}\label{eq:1112}
t^{1,1}(w)\,t^{1,2}(z)\sim f_3(z,w)\,\fF^{2,1}(z)\,k^2(z)\,k^1(w)-3\,g(z,w)
\,\fF^{2,1}(w)\,k^2(w)\,k^1(z)\,.
\end{equation}
 The final step is to normal order the product $t^{1,1}(w)\,t^{1,2}(z)$ 
using the equality \eqref{eq:EF} for $i=j=1$ proved in the previous 
item  to get 
\begin{equation*}
t^{1,1}(w)\,t^{1,2}(z)\sim k^1(w)\,\fF^{2,1}(z)\,k^2(z)+3\,g(z,w)\,
\fF^{2,1}(w)\big(k^1(w)\,k^2(z)- k^1(z)\,k^2(w)\big)\,.
\end{equation*}

Substituting the latter relation to \eqref{eq:1112} and observing that all unwanted terms 
cancel each other after normal ordering one proves \eqref{eq:kFF5}.
Considering relation $\Rel{21;11}$ and performing analogous calculations 
one gets the normal ordering rule for the product $\eE^{1,2}(z)\,k^1(w)$.

\item $\dep=4$. 
The commutativity $[k^1(z),k^1(w)]=0$ is proved similarly from the relation $\Rel{11;11}$ by 
observing that after normal ordering of all normal ordered products of the Gaussian 
coordinates having either $\fF^{j,i}(\cdot)$ on the left or 
$\eE^{i,j}(\cdot)$ on the right cancel each other.

\end{itemize}

Now we prove the centrality of $\fzz(z)$ given by \eqref{eq:cen-z}.
 Since all 
diagonal Gaussian coordinates commute it is sufficient to verify the commutativity 
of the combination $\fzz(z)$ with 
the Gaussian coordinates $\eE^{i,i+1}(w)$ and $\fF^{i+1,i}(w)$ for $i=1,2$. 
We check commutativity with $\fF^{2,1}(w)$ and $\fF^{3,2}(w)$ since the 
verification for the Gaussian coordinates $\eE^{1,2}(w)$ and $\eE^{2,3}(w)$
is the same.  Using the relations \eqref{eq:kFF3}
and \eqref{eq:kFF5} one gets that 
\begin{equation*}
k^2(z-3\,c)\,k^1(z)\,\fF^{2,1}(w)\,k^1(z)^{-1}k^2(z-3\,c)^{-1}=\fF^{2,1}(w)\,.
\end{equation*}
Then the equality \eqref{eq:kFF1} provides the commutativity $[\fzz(z),\fF^{2,1}(w)]=0$.

The case of the Gaussian coordinate $\fF^{3,2}(w)$ 
is more complicated since 
all the diagonal Gaussian coordinates $k^j(z)$, $j=1,2,3$ do not commute with it. 
From the relation  \eqref{eq:kFF6} we can deduce that 
\begin{equation*}
k^1(z)\,\fF^{3,2}(z-c)\,k^1(z)^{-1}=\fF^{3,2}(z-3\,c)\,.
\end{equation*} 
Using the first equality in \eqref{eq:kEF-sp} which
is a direct consequence of the relation
\eqref{eq:kFF2}, already proved, and this equality, we get that 
\begin{equation*}
k^3(z-3\,c)\,k^3(z-2\,c)\,\fF^{3,2}(w)\,k^3(z-2\,c)^{-1}\,k^3(z-3\,c)^{-1}=
\frac{h(w,z)}{h_3(w,z)}\,\fF^{3,2}(w)+\frac{2\,\fF^{3,2}(z-3\,c)}{h_3(w,z)}
\end{equation*}
and 
\begin{equation*}
k^1(z)^{-1}\,\fF^{3,2}(w)\,k^1(z)=
\frac{h_3(w,z)}{h(w,z)}\,\fF^{3,2}(w)-\frac{2\,\fF^{3,2}(z-c)}{h(w,z)}\,.
\end{equation*}
Combining these relations we  find that the combination
\begin{equation*}
\wzz_1(z)=k^1(z)\,k^3(z-2\,c)^{-1}\,k^3(z-3\,c)^{-1}
\end{equation*}
commutes with the Gaussian coordinate $\fF^{3,2}(w)$. 

Similar but slightly more lengthly computations show that another
combination of the diagonal 
Gaussian coordinates 
\begin{equation*}
\wzz_2(z)=k^1(z-2\,c)\,k^2(z-3\,c)\,k^2(z-5\,c)\,k^3(z-6\,c)\,k^3(z-5\,c)^{-1}
\end{equation*}
also commute with Gaussian coordinate $\fF^{3,2}(w)$. 
Since $\fzz(z)=\wzz_1(z)\,\wzz_2(z)$ this proves that the element $\fzz(z)$ is central.

\section{Proof of theorem~\ref{thm:main} and 
proposition~\ref{pr:Ser-rel}}\label{app:AppD}

To prove theorem~\ref{thm:main} for the Gaussian coordinates $\fF^{j,i}(z)$ we 
 use the following lemma.

\begin{lemma}\label{lem:ZM-ac}
The normal ordering relations of the proposition~\ref{pr:nor-ord} imply the following 
action of the screening operators on the generating Gaussian coordinates
\begin{equation}\label{eq:ZM-k}
\begin{split}
\cS^F_1\big(k^1(z)\big)&=3\,\fF^{2,1}(z)\,k^1(z),\qquad \quad
\cS^F_2\big(k^1(z)\big)=-\,2\,\fF^{3,2}(z-3\,c)\,k^1(z)\,,\\
\cS^F_1\big(k^2(z)\big)&=-\,3\,\fF^{2,1}(z)\,k^2(z),\qquad 
\cS^F_2\big(k^2(z)\big)=\fF^{3,2}(z)\,k^2(z)\,,\\
\cS^F_1\big(k^3(z)\big)&=0,\qquad\qquad\qquad\qquad\ \,
\cS^F_2\big(k^3(z)\big)=-\,\fF^{3,2}(z)\,k^3(z)\,,
\end{split}
\end{equation}
\begin{equation}\label{eq:ZM-E}
\cS^F_j\Big(\eE^{i,i+1}(z)\Big)=\delta^{i,j}\,\nusp_i \Big(1-k^i(z)\,k^{i+1}(z)^{-1}\Big),\quad
i,j=1,2\,.
\end{equation}
\end{lemma}
\begin{proof}
By a direct inspection. 
\end{proof}

In order to find expressions for all upper-diagonal Gaussian coordinates 
$\fF^{j,i}(z)$ in terms of the generating ones $\fF^{i+1,i}(z)$, $i=1,2$ we first use the equality 
\eqref{eq:Sc-F} for $j=2,3$ and  $3'\leq i\leq j-2$. This is because expressions 
for such monodromy entries $t^{i,j}(z)$ in terms of Gaussian coordinates use only 
independent diagonal Gaussian coordinates $k^j(z)$. 

Using lemma~\ref{lem:ZM-ac} and equality \eqref{eq:Sc-F} for 
$(\ell,i,j)$ equal to $(2,2,3)$, and  $(1,1,2)$  one can calculate 
\begin{equation}\label{eq:ZM-F1}
\cS^F_2\Big(\fF^{3,2}(z)\Big)=\fF^{3,2}(z)^2,\quad 
\cS^F_1\Big(\fF^{2,1}(z)\Big)=3\,\fF^{2,1}(z)^2\,.
\end{equation}
Then considering equality  \eqref{eq:Sc-F} for 
$(\ell,i,j)$ equal to $(1,2,3)$, $(2,1,2)$ and  $(2,1,3)$ one gets 
\begin{subequations}\label{eq:ZM-F2}
\begin{equation}\label{eq:ZM-F2a}
\fF^{3,1}(z)=-\,\frac13\,\cS^F_1\big(\fF^{3,2}(z)\big)\,,
\end{equation}
\begin{equation}\label{eq:ZM-F2b}
\fF^{2,0}(z)=\frac{1}{\sqrt2}\Big( \cS^F_2\big(\fF^{2,1}(z)\big)
+\fF^{2,1}(z)\,\fF^{3,2}(z)-\fF^{3,1}(z)\Big)\,,
\end{equation}
\begin{equation}\label{eq:ZM-F2c}
\fF^{3,0}(z)=\frac{1}{\sqrt2}\Big(
\cS^F_2\big(\fF^{3,1}(z)\big)- \fF^{3,1}(z)\,\fF^{3,2}(z)\Big)\,.
\end{equation}
Then considering equality  \eqref{eq:Sc-F} for 
$(\ell,i,j)$ equal  $(2,0,2)$ and  $(2,0,3)$ one gets 
\begin{equation}\label{eq:ZM-F3a}
\fF^{2,1'}(z)=\frac{1}{\sqrt2}\Big(-\cS^F_2\big(\fF^{2,0}(z)\big)
-\fF^{2,0}(z)\,\fF^{3,2}(z)+\fF^{3,0}(z)\Big)\,,
\end{equation}
\begin{equation}\label{eq:ZM-F3b}
\fF^{3,1'}(z)=\frac{1}{\sqrt2}\Big(-\cS^F_2\big(\fF^{3,0}(z)\big)
+\fF^{3,0}(z)\,\fF^{3,2}(z)\Big)\,.
\end{equation}
Similarly, from the equality  \eqref{eq:Sc-F} for 
$(\ell,i,j)$ equal to $(1,1',3)$,  $(1,1',2)$, $(2,2',2)$, and  $(2,3',2)$
one gets respectively
\begin{equation}\label{eq:ZM-F4a}
\fF^{3,2'}(z)=\frac{1}{3}\,\cS^F_1\big(\fF^{3,1'}(z)\big)\,,
\end{equation} 
\begin{equation}\label{eq:ZM-F4b}
\fF^{2,2'}(z)=\frac{1}{3}\,\Big(\cS^F_1\big(\fF^{2,1'}(z)\big)-3\,\fF^{2,1'}(z)\,\fF^{2,1}(z)\Big)\,,
\end{equation}
\begin{equation}\label{eq:ZM-F4c}
\fF^{2,3'}(z)=\cS^F_2\big(\fF^{2,2'}(z)\big)+\fF^{2,2'}(z)\,\fF^{3,2}(z)- 
\fF^{3,2'}(z)\,,
\end{equation}
\begin{equation}\label{eq:ZM-F4d}
\fF^{3,3'}(z)=\cS^F_2\big(\fF^{2,3'}(z)\big)+\fF^{2,3'}(z)\,\fF^{3,2}(z)=
\cS^F_2\big(\fF^{3,2'}(z)\big)-\fF^{3,2'}(z)\,\fF^{3,2}(z)\,.
\end{equation}
\end{subequations}

The use of 
 \eqref{eq:Sc-F} for other upper-diagonal entries $t^{i,j}(z)$ is not easy since 
 we have to implement effectively the value of the central element $\fzz(z)=\mathbf{1}$ 
  in the corresponding 
 relations. Instead, we use the symmetry relation \eqref{eq:GC10} to find expressions 
 for the Gaussian coordinates $\fF^{i,j}(z)$ for $j+2\leq i\leq 3$, $j=2',3'$
 in terms of the generating ones $\fF^{i+1,i}(z)$, $i=1,2$. 
Then, their explicit expressions 
follow from the formulas \eqref{eq:ZM-F2} and the symmetry relations 
\eqref{eq:GC10} for $j=2,3$ and $3'\leq i\leq j-2$. 

It remains to find an explicit expression for the Gaussian coordinate $\fF^{1,1'}(z)$. 
To do this we take the coefficient at $w^{-1}$ in  the $RTT$ relation $\Rel{01;1'0}$
to get the relation 
\begin{equation}\label{eq:ZM-F5}
\cS^F_2\big(t^{0,1}(z)\big)=-\,\sqrt2\,t^{1',1}(z)\,.
\end{equation}
Substituting in this relation the Gaussian decomposition of monodromy entries,
using lemma~\ref{lem:ZM-ac} and equations \eqref{eq:ZM-F3a}, \eqref{eq:ZM-F3b},
\eqref{eq:EF-rel1} one gets 
\begin{equation}\label{eq:ZM-F6}
\fF^{1,1'}(z)=\cS^F_2\big(\fF^{3,2}(z-3\,c)\big)-2\,
\fF^{3,2}(z-3\,c)^{2} = - \fF^{3,2}(z-3\,c)^{2} \,.
\end{equation}

A similar procedure can be implemented to express all low-diagonal 
Gaussian coordinates $\eE^{i,j}(z)$ through the generating ones $\eE^{i,i+1}(z)$
 and commutators with zero modes $\eE^{i,i+1}_{[0]}$, $i=1,2$. 
\qed

Returning to the proof of proposition~\ref{pr:Ser-rel} we 
prove only equalities \eqref{eq:FF1}, \eqref{eq:FF12}, and \eqref{eq:FFS1}, 
\eqref{eq:FFS2}, the proof  for the Gaussian coordinates $\eE^{i,i+1}(z)$, $i=1,2$ 
being the same. 

To prove \eqref{eq:FF1} and \eqref{eq:FF12}
one has to consider relations $\Rel{i\,i+1;i\, i+1}$, $i=1,2$ 
and $\Rel{23;12}$. One can see that the former relations 
are equivalent to commutativity $\big[t^{i,i+1}(z),t^{i,i+1}(w)\big]=0$.  Then 
\eqref{eq:FF1} and \eqref{eq:FF12}
follow from the normal ordering relations for Gaussian coordinates. 
For example, the relation $\Rel{23;12}$ after such a normal ordering becomes the 
relation between Gaussian coordinates 
\begin{equation}\label{eq:2312}
\begin{split}
&h(z,w)\,g(z,w)^{-1}\,\fF^{3,2}(z)\,\fF^{2,1}(w)=
h(z,w)\,h_3(z,w)\,\fF^{2,1}(w)\,\fF^{3,2}(z)-3\,h(z,w)\,\fF^{3,1}(z)\,+\\
&\qquad\qquad+\sqrt2\,g(z,w)^{-1}\,\fF^{2,0}(w)+
h_3(z,w)\Big(\fF^{3,1}(w)-\fF^{2,1}(w)\fF^{3,2}(w)\Big)\,.
\end{split}
\end{equation}
Evaluating this relation at $z=w-c$ we get the equality for the Gaussian coordinates 
\begin{equation}\label{eq:2312a}
\fF^{2,0}(w)=\sqrt2\,\Big(\fF^{3,1}(w)-\fF^{2,1}(w)\fF^{3,2}(w)\Big)\,.
\end{equation}
Combination of this relation with \eqref{eq:ZM-F2b} yields the relation 
\begin{equation}\label{eq:str}
\fF^{2,0}(z)=\frac{\sqrt2}{3}\,\cS^F_2\big(\fF^{2,1}(z)\big)\,.
\end{equation}
Substituting \eqref{eq:2312a} to \eqref{eq:2312} one gets 
\begin{equation*}
g(z,w)^{-1}\,\fF^{3,2}(z)\,\fF^{2,1}(w)=
h_3(z,w)\,\fF^{2,1}(w)\,\fF^{3,2}(z)-3\,\fF^{3,1}(z)+\frac{3}{\sqrt2}\,\fF^{2,0}(w)
\end{equation*}
which coincides with \eqref{eq:FF12} 
due to \eqref{eq:ZM-F2a} and \eqref{eq:str}.

Finally, the last relations for the simple root Gaussian coordinates 
which we have to get from the $RTT$ realization of the Yangian $\YR(\fg_2)$ are the Serre 
relations \eqref{eq:FFS1} and \eqref{eq:FFS2}. It was shown in \cite{L93MY} that 
 to prove these relations it is sufficient to prove that 
\begin{equation}\label{eq:SR-L}
\cS^F_1\,\cS^F_1\Big(\fF^{3,2}(z)\Big)=0,\qquad 
\cS^F_2\,\cS^F_2\,\cS^F_2\,\cS^F_2\Big(\fF^{2,1}(z)\Big)=0\,.
\end{equation}
The first relation follows from  
\eqref{eq:SR31} and \eqref{eq:ZM-F2a}. 
To prove the second relation 
in \eqref{eq:SR-L} we start from $\Rel{23;1'3}$ to get 
\begin{equation*}
\cS^F_2\Big(t^{1',3}(z)\Big)=0\,.
\end{equation*}
Using expression for $t^{1',3}(z)=\fF^{3,1'}(z)\,k^3(z)$ and the lemma~\ref{lem:ZM-ac}
we get from this equality 
\begin{equation*}
\cS^F_2\Big(\fF^{3,1'}(z)\Big)=\fF^{3,1'}(z)\,\fF^{3,2}(z)\,.
\end{equation*}
Using formulas \eqref{eq:ZM-F1},  \eqref{eq:ZM-F2c}, and  \eqref{eq:ZM-F3b}
we can rewrite the latter equality as follows
\begin{equation}\label{eq:SR-5}
\cS^F_2\,\cS^F_2\,\cS^F_2\Big(\fF^{3,1}(z)\Big)=3\,
\cS^F_2\,\cS^F_2\Big(\fF^{3,1}(z)\Big)\,\fF^{3,2}(z)\,.
\end{equation}
Combining \eqref{eq:2312a}  and \eqref{eq:ZM-F2b}
one gets 
\begin{equation*}
\fF^{3,1}(z)=\fF^{2,1}(z)\,\fF^{3,2}(z)+\frac13\,\cS^F_2\Big(\fF^{2,1}(z)\Big)\,.
\end{equation*}
Substituting this relation to \eqref{eq:SR-5} and using systematically 
the first equality from \eqref{eq:ZM-F1} we prove the second Serre relation in
\eqref{eq:SR-L}.  
\qed

\section{Yangian $\YD(\fg_2)$}\label{app:NewDrYan}

Let $\fg$ be  the simple Lie 
algebra  $\fg_2$ of the exceptional type  $G_2$.
Let $\rt_1$ and $\rt_2$ be simple roots of $\fg_2$ labeled
according to the Dynkin diagram for $\fg_2$
\begin{center}
\begin{picture}(100,15)
\put(10,0){$\circ$}\put(10.5,7){$\scriptstyle 1$}
\put(14,4){\line(1,0){27}}\put(14,2.5){\line(1,0){27}}\put(14,1){\line(1,0){27}}
\put(24,0){$>$}
\put(40,0){$\circ$}\put(40.5,7){$\scriptstyle 2$}
\end{picture}
\end{center}
This diagram shows that $\rt_1$ is a long root while $\rt_2$ is a short one. 

Let $\fb_{a,b}$ and $\fa_{a,b}$ be respectively the symmetric matrix of the 
normalized  simple root scalar products and the Cartan matrix of $\fg$:
\begin{equation}\label{eq:Cmat}
 \fb_{a,b}=(\rt_a,\rt_b)/2=\nusp_a\, \fa_{a,b}/2,\qquad 
\nusp_a=1+2\,\delta^{a,1}=(\rt_a,\rt_a)/2
\end{equation} 
or \begin{equation}\label{eq:Cmat1}
\fb=\left(\begin{array}{cc}
 3&-3/2\\[2mm] -3/2&1
 \end{array}\right),\qquad 
 \nusp=\left(\begin{array}{cc}
 3&0\\[2mm] 0&1
 \end{array}\right),\qquad
 \fa=\left(\begin{array}{cc}
 2&-1\\[2mm] -3&2
 \end{array}
 \right).
\end{equation}
Let $\fm_{a,b}=1-\fa_{a,b}$ for $a\not= b$. 

\begin{defi}\label{def:YD}\cite{Dnew}
Yangian $\YD(\fg_2)$ is a unital associative algebra generated by the elements  
$\hD^a_{[n]}$, $\xiD^{a,\pm}_{[n]}$ subjected to the relations for $n,n_1,n_2,\ldots
n_{\fm_{a,b}}\geq 0$
\begin{subequations}\label{eq:YD1}
\begin{equation}\label{eq:YD1a}
\big[\hD^a_{[n_1]},\hD^b_{[n_2]}\big]=0,\qquad 
\big[\hD^a_{[0]},\xiD^{b,\pm}_{[n]}\big]=\pm\, 2\,\fb_{a,b}\,\xiD^{b,\pm}_{[n]},\qquad 
\big[\xiD^{a,+}_{[n_1]},\xiD^{b,-}_{[n_2]}\big]=\delta^{a,b}\,\hD^a_{[n_1+n_2]}\,,
\end{equation}
\begin{equation}\label{eq:YD1b} 
\big[\hD^a_{[n_1+1]},\xiD^{b,\pm}_{[n_2]}\big]-
\big[\hD^a_{[n_1]},\xiD^{b,\pm}_{[n_2+1]}\big]=
\pm\, \fb_{a,b}\,\big\{\hD^a_{[n_1]},\xiD^{b,\pm}_{[n_2]}\big\}\,,
\end{equation}
\begin{equation}\label{eq:YD1c} 
\big[\xiD^{a,\pm}_{[n_1+1]},\xiD^{b,\pm}_{[n_2]}\big]-
\big[\xiD^{a,\pm}_{[n_1]},\xiD^{b,\pm}_{[n_2+1]}\big]=
\pm\, \fb_{a,b}\,\big\{\xiD^{a,\pm}_{[n_1]},\xiD^{b,\pm}_{[n_2]}\big\}\,,
\end{equation}
\begin{equation}\label{eq:YD1d} 
\mathop{\rm Sym}\limits_{n_1,\ldots,n_{\fm_{a,b}}}\big[\xiD^{a,\pm}_{[n_1]},
\big[\xiD^{a,\pm}_{[n_2]},\cdots\big[\xiD^{a,\pm}_{[n_{\fm_{a,b}}]},
\xiD^{b,\pm}_{[n]}\big]\cdots\big]\big]=0,\quad a\not=b\,.
\end{equation}
\end{subequations}
where $\{A,B\}=A\,B+B\,A$. 
\end{defi}

One can see from this definition that the renormalized 
zero modes 
$\hD^a_{[0]}/\nusp_a$ and $\xiD^{a,\pm}_{[0]}/\sqrt{\nusp_a}$ satisfy the commutation relations 
of the Chevalley generators of the simple Lie algebra $\fg_2$. 
These generators being considered as elements of $\YD(\fg_2)$ form 
the associative algebra which is isomorphic to $U(\fg_2)$.
Let $\Delta_+$ be a set of all positive roots for the algebra $\fg_2$:
$\Delta_+:\{\rt_1,\rt_1+\rt_2, 2\,\rt_1+3\,\rt_2,
\rt_1+2\,\rt_2, \rt_1+3\,\rt_2, \rt_2\}$.
 Let $\gamma=\rt_{a_1}+\ldots+\rt_{a_p}$
be a decomposition of the positive root $\gamma$ in a sum of simple roots, where
$a_1,\ldots,a_p\in\{1,2\}$ such that 
\begin{equation}\label{eq:YD3}
\xiD^{\pm\gamma}_{[0]}=\big[\xiD^{a_1,\pm}_{[0]},\big[\xiD^{a_2,\pm}_{[0]},\cdots,\big[
\xiD^{a_{p-1},\pm}_{[0]},\xiD^{a_p,\pm}_{[0]}\big]\cdots \big]\big]
\end{equation}
are nonzero elements of $\fg_2$ corresponding 
to the composed roots $\pm\gamma$. 

Starting from the definition~\ref{def:YD} we define 
$\xiD^{\pm\gamma}_{[n]}$, $n>0$, by the multiple commutators 
\begin{equation}\label{eq:YD3a}
\xiD^{\pm\gamma}_{[n]}=\big[\xiD^{a_1,\pm}_{[0]},\big[\xiD^{a_2,\pm}_{[0]},\cdots,\big[
\xiD^{a_{p-1},\pm}_{[0]},\xiD^{a_p,\pm}_{[n]}\big]\cdots \big]\big]\,,
\end{equation}
where the order on $a_1,...,a_p$ is the same as in relation \eqref{eq:YD3}.

It is possible to introduce   total 
ordering $\prec$  on the set 
$\{\hD^{a}_{[n]}, \xiD^{\pm\gamma}_{[n]}\}$ for $\gamma\in\Delta_+$, $a\in\{1,2\}$, $n\geq0$
such that \cite{L93}
\begin{equation}\label{eq:YD4}
\xiD^{-\gamma}_{[n_1]}\prec \hD^{a}_{[n_2]}\prec \xiD^{\gamma'}_{[n_3]}\,,
\end{equation}
where $\gamma,\gamma'\in\Delta_+$, $a\in\{1,2\}$, $n_1,n_2,n_3\geq 0$.
This total ordering was described in {\it loc. cit.} and it was proved in 
\cite{L93,FT18} that the  ordered monomials in 
$\xiD^{-\gamma}_{[n_1]}$,   $\hD^{a}_{[n_2]}$ and   $\xiD^{\gamma}_{[n_3]} $ 
form a PBW basis of $\YD(\fg_2)$.

Let $\hD^a_{[n]}$, $\xiD^{a,\pm}_{[n]}$ for $a\in\{1,2\}$, $n\geq0$ be generators of 
the Yangian $\YD(\fg_2)$ given by definition~\ref{def:YD}. Gather these generators 
into generating series 
\begin{equation}\label{eq:YD-gs}
\hD^a(z)=\mathbf{1}+\sum_{n\geq 0}\hD^a_{[n]}\,(z/c)^{-n-1},\qquad
\xiD^{a,\pm}(z)=\sum_{n\geq 0}\xiD^{a,\pm}_{[n]}\,(z/c)^{-n-1}\,.
\end{equation}

\begin{prop}\label{pr:RD-iso}
There is following isomorphism between Yangians $\YD(\fg_2)$ and $\YR(\fg_2)$ 
given by the equalities for $a\in\{1,2\}$
\begin{equation}\label{eq:RD-is1}
\hD^a(z)=\frac{k^a(z+c\,x_a)}{k^{a+1}(z+c\,x_a)},\quad 
\xiD^{a,+}(z)=\frac{\eE^{a,a+1}(z+c\,x_a)}{\sqrt{\nusp_a}},\quad 
\xiD^{a,-}(z)=\frac{\fF^{a+1,a}(z+c\,x_a)}{\sqrt{\nusp_a}}\,,
\end{equation}
where $x_2\in\CC$ is arbitrary and $x_1=x_2-\fb_{1,2}=x_2+3/2$. 
The modes
$\hD^a_{[n]}$ can be uniquely defined through modes $k^{a+1}_{[n]}$ for $a=1,2$
using the relation \eqref{eq:sp-k}.  
\end{prop}
\begin{proof}
The statement of proposition follows from comparing of the relations between 
generating series in $\YR(\fg_2)$ and generating series \eqref{eq:YD-gs}
in $\YD(\fg_2)$. For example, 
the relations of proposition~\ref{pr:nor-ord}  allow to verify an isomorphism 
\eqref{eq:RD-is1} for the case $a=2$.  Let ${\rm H}^2(z)=k^2(z)\,k^3(z)^{-1}$. 
Then, the relations \eqref{eq:kFF2} and \eqref{eq:kFF4} yields 
\begin{equation*}
(z-w)\,\big[{\rm H}^2(z),\fF^{3,2}(w)\big]=-\,c\,\big\{{\rm H}^2(z),\fF^{3,2}(w)-\fF^{3,2}(z)\big\}\,.
\end{equation*} 
Expanding these relation in series over $z^{-n_1-1}$ and $w^{-n_2-1}$ 
we found the relations equivalent to \eqref{eq:YD1b} for 'minus' sign and $a=b=2$ with 
identification given by \eqref{eq:RD-is1} with arbitrary shift parameter $x_2$. 
Analogously, considering the relation $[t^{2,3}(z),t^{2,3}(w)]=0$ we can show 
the relation \eqref{eq:YD1c} for 'minus' sign and $a=b=2$.
The cases of the relations for 'plus' signs and $a=b=2$
can be analogously identified with corresponding relations for the 
modes of the Gaussian coordinates. 

The relations \eqref{eq:FF1} and  \eqref{eq:FF12}
can be written in the form 
\begin{equation}\label{eq:STR}
\begin{split}
(z-w)\big[\fF^{a+1,a}(z),\fF^{b+1,b}(w)\big]&=
c\, \cS^F_a\big(\fF^{b+1,b}(w)\big)+c\, \cS^F_b\big(\fF^{a+1,a}(z)\big)\\
&\quad -c\,\fb_{ab}\,\begin{cases}
2\,\fF^{a+1,a}(z)\,\fF^{b+1,b}(w),&a<b\,,\\
\big\{\fF^{a+1,a}(z),\fF^{b+1,b}(w)\big\},&a=b\,,
\end{cases}
\end{split}
\end{equation} 
where $\fb_{a,b}$ is normalized matrix \eqref{eq:Cmat1} of the scalar products of the  
simple roots for the exceptional simple Lie algebra $\fg_2$. 
Substituting into this relation the Gaussian coordinates $\fF^{a+1,a}(z)=\sqrt{\nusp_a}\, \xiD^{a,-}(z-c\,x_a)$
in terms of the Drinfeld's generating series \eqref{eq:YD-gs}, using 
the difference  $x_1-x_2=-\fb_{1,2}=3/2$ and expanding the relations 
\eqref{eq:STR} in series over $z^{-n_1-1}$ and $w^{-n_2-1}$ we obtain 
\eqref{eq:YD1c} for 'minus' relation. 
\end{proof}

\section{The seven-dimensional representation of $\fg_2$}\label{app:AppB}

The commutation and Serre relations for the algebra $\fg_2$ in terms 
of Chevalley generators $h_{\rt_a}$, $e_{\rt_a}$, $f_{\rt_a}$, $a\in\{1,2\}$ are   
\begin{equation}\label{eq:g2}
\begin{split}
[h_{\rt_a},e_{\rt_b}]&=\fa_{a,b}\ e_{\rt_b},\qquad 
[h_{\rt_a},f_{\rt_b}]=-\ \fa_{a,b}\ f_{\rt_b},\qquad 
[e_{\rt_a},f_{\rt_b}]=\delta^{a,b}\ h_{\rt_a}\,,\\
{\rm ad}^{1-\fa_{a,b}}_{e_{\rt_a}}\ e_{\rt_b}&=0,\qquad 
{\rm ad}^{1-\fa_{a,b}}_{f_{\rt_a}}\ f_{\rt_b}=0,\qquad a\not=b,\qquad
\fa_{a,b}=\left(\begin{array}{cc}2&-1\\-3&2\end{array}\right).
\end{split}
\end{equation}

The explicit form of the simple roots generators of $\fg_2$ 
with $\rt_2$ (short root) and $\rt_1$ (long root)
in the finite-dimensional representation $V_7$ used in this paper is 
\begin{equation}\label{eq:spnr}
\begin{split}
h_{\rt_1} &=   \ee^{2',2'} - \ee^{1',1'} + \ee^{1,1} - \ee^{2,2}\,,\\
 h_{\rt_2} &=  \ee^{3',3'} - \ee^{2',2'} + 2\, \ee^{1',1'} - 2\, \ee^{1,1} + 
 \ee^{2,2} -    \ee^{3,3}\,,\\
     e_{\rt_1} &= \ee^{2',1'} - \ee^{1,2},\qquad
     e_{\rt_2} = \ee^{3',2'} - \sqrt{2}\,\ee^{1',0} + \sqrt{2}\,\ee^{0,1} - \ee^{2,3}\,, \\
  f_{\rt_1} &= \ee^{1',2'} - \ee^{2,1},\qquad 
  f_{\rt_2} = \ee^{2',3'} - \sqrt{2}\,\ee^{0,1'} + \sqrt{2}\,\ee^{1,0} - \ee^{3,2}\,.
  \end{split}
\end{equation}
From the expression of the simple root generators, we deduce composed roots generators
\begin{equation}\label{eq:cpnr}
\begin{split}
  e_{\rt_1+\rt_2} &= [e_{\rt_2}, e_{\rt_1}] =  
  \ee^{3',1'} + \sqrt{2}\ee^{2',0} - \sqrt{2}\ee^{0,2} - \ee^{1,3},\quad 
  f_{\rt_1+\rt_2}=e_{\rt_1+\rt_2}^{\rm T}\,,\\
   e_{\rt_1+2\rt_2} &= \frac{1}{2\sqrt{2}} [e_{\rt_2}, e_{\rt_1+\rt_2}] = 
    \ee^{3',0} - \frac{1}{\sqrt{2}} \ee^{2',1} + \frac{1}{\sqrt{2}} \ee^{1',2} - \ee^{0,3},
   \quad f_{\rt_1+2\rt_2}=e_{\rt_1+2\rt_2}^{\rm T}\,,\\
  e_{\rt_1+3\rt_2} &= -\frac{\sqrt{2}}{3} [e_{\rt_2}, e_{\rt_1+2\rt_2}] =  \ee^{3',1} - 
  \ee^{1',3},\quad f_{\rt_1+3\rt_2}=e_{\rt_1+3\rt_2}^{\rm T}\,,\\
   e_{2\rt_1+3\rt_2} &= [e_{\rt_1}, e_{\rt_1+3\rt_2}] =  \ee^{3',2} - \ee^{2',3},\quad 
   f_{2\rt_1+3\rt_2}=e_{2\rt_1+3\rt_2}^{\rm T}\,.
\end{split}
\end{equation}
In terms of these generators the matrix $\Omega_{12}$ takes the form
\begin{equation}\label{eq:Omfd}
\begin{split}
  \Omega_{12} =&\  2 h_{\rt_2} \otimes h_{\rt_2} + 6 h_{\rt_1} \otimes h_{\rt_1} 
  + 3  h_{\rt_2} \otimes h_{\rt_1} + 3 h_{\rt_1} \otimes h_{\rt_2}  \\
&+  e_{\rt_2} \otimes f_{\rt_2} + 3 e_{\rt_1} \otimes f_{\rt_1} + 
e_{\rt_1+\rt_2} \otimes f_{\rt_1+\rt_2} + 2 e_{\rt_1+2\rt_2} \otimes f_{\rt_1+2\rt_2}  \\ 
 &+3 e_{\rt_1+3\rt_2} \otimes f_{\rt_1+3\rt_2} + 
  3 e_{2\rt_1+3\rt_2} \otimes f_{2\rt_1+3\rt_2}  + (e \leftrightarrow f)\,.
\end{split}
\end{equation}

The zero modes of the generating Gaussian coordinates $\eE^{i,i+1}(u)$, $\fF^{i+1,i}(u)$, 
$k^{i+1}(u)$ for $i=1,2$ used in this paper are expressed through the Chevalley generators 
in the representation $V_7$ as follows
\begin{equation*}
\eE^{i,i+1}_{[0]}= -\, \varrho_i\,  e_{\rt_i}\,,\qquad \fF^{i+1,i}_{[0]}=  -\,\varrho_i\,   f_{\rt_i}\,,\qquad 
k^i_{[0]}-k^{i+1}_{[0]}= \, \varrho_i\,   h_{\rt_i}\,,
\end{equation*} 
where $\varrho_i=1+2\delta_{i,1}$ and, in agreement with \eqref{eq:sp-k}, $k^1_{[0]}=k^3_{[0]}-k^2_{[0]}=-h_{\rt_2}$.

\end{document}